\documentclass{iopjournal}

\usepackage{hyperref}
\usepackage{graphicx}
\usepackage{siunitx}
\DeclareSIUnit\litre{l}
\usepackage{xcolor}
\usepackage{xspace}
\usepackage{amsmath}
\usepackage{amssymb}
\usepackage{cite}
\usepackage{enumitem}
\usepackage{adjustbox}

\newcommand{\state}[3] {{}^{#1}\mathrm{#2}_{#3}}
\newcommand{\species}[3][] {{}^{#1}\mathrm{#2}^{#3}}
\newcommand{\transition}[2] {#1 \mbox{--} #2}
\newcommand{\dtransition}[2] {#1 \leftarrow #2}
\newcommand{\Erec} {E_\mathrm{rec}}
\newcommand{\textisotope}[2][] {\textsuperscript{#1}#2\xspace}
\newcommand{\textisotopeion}[3][] {\textsuperscript{#1}#2\textsuperscript{#3}\xspace}
\newcommand{\Sr} {\textisotope[87]{Sr}}
\newcommand{\YbPlus} {\textisotopeion[171]{Yb}{+}}
\DeclareSIUnit\bar{bar}

\begin{document}
    \articletype{Paper}
    
    \title{A strontium optical lattice clock with \num{2.5e-18} systematic uncertainty}
    
    \author{
        Joshua Klose\orcid{0000-0001-7119-7283},
        Kilian Stahl\orcid{0009-0008-6095-3993},
        Roman Schwarz$^*$\orcid{0000-0002-5841-5597},
        Erik Benkler\orcid{0000-0001-7907-849X},
        Melina Filzinger\orcid{0000-0001-5612-2240},
        Martin Steinel\orcid{0000-0002-4876-083X},
        Johannes Rahm\orcid{0000-0002-4832-8043},
        Navraj Poudel$^\dagger$\orcid{0000-0002-5929-6235},
        Nils Huntemann\orcid{0000-0002-1876-0513},
        Stefan Weyers\orcid{0000-0003-4484-6481},
        S\"oren D\"orscher\orcid{0000-0002-3331-4001},
        and
        Christian Lisdat\orcid{0000-0002-4705-8854}
    }

    \affil{Physikalisch-Technische Bundesanstalt, Bundesallee 100, 38116 Braunschweig, Germany}

    \affil{$^*$ Present address: Deutsches Zentrum für Luft und Raumfahrt, Institut f\"ur Satellitengeod\"asie und Inertialsensorik, Callinstrasse 30b, 30167 Hannover, Germany}

    \affil{$^\dagger$ Present address: Quantum Light \& Matter, Department of Physics, Durham University, South Road, Durham DH1~3LE, United Kingdom}
    
    \email{christian.lisdat@ptb.de}
    
    \keywords{optical clock,
              strontium lattice clock,
              absolute frequency,
              systematic uncertainty
              }

    \begin{abstract}
        We report on the laboratory strontium lattice clock PTB-Sr3, which is based on the transition \transition{$(5s5p)\,\state{3}{P}{0}$}{$(5s^2)\,\state{1}{S}{0}$} in neutral \Sr.
        The clock uses a physics package designed to provide a highly homogeneous thermal environment, which is described in detail, and reaches a total systematic uncertainty of \num{2.5e-18} for operation near room temperature.
        During the evaluation of PTB-Sr3, we have identified and resolved the causes of inconsistencies observed in previous clock comparisons and other anomalous behaviour of the clock, including a frequency bias related to the clock laser.
        We report an optical frequency ratio $\nu(\mathrm{\textisotopeion[171]{Yb}{+}}, \mathrm{E3}) / \nu({}^{87}\mathrm{Sr}) = 1.495\,991\,618\,544\,900\,570(15)$ with respect to the electric-octupole (E3) clock transition of \textisotopeion[171]{Yb}{+} at \qty{642}{\tera\hertz}, reaching a fractional uncertainty of \num{1.0e-17} and improving the consistency with other observations substantially.
        We further report the absolute frequency measured with respect to the primary frequency standards CSF1 and CSF2, $\nu(\mathrm{\Sr}) = \qty{429228004229873.069(73)}{\hertz}$, which is in agreement with previous determinations.
    \end{abstract}

    \section{Introduction}
    \label{sec:intro}
    Optical atomic frequency standards have reached systematic fractional frequency uncertainties at the level of $10^{-18}$ and below \cite{mcg18, aep24, mar25, arn26a, lin25c, jia26b, fil26, zha26} and fractional frequency instabilities of few $10^{-17} / \sqrt{\tau / \unit{\second}}$ \cite{sch17, oel19}, where $\tau$ is the averaging time, outperforming present primary frequency standards (PFSs) by more than two orders of magnitude \cite{wey18, bea24a}.
    While microwave frequency standards will remain crucial to the global time and frequency infrastructure for years to come, a revision of the definition of the unit of time in the International System of Units, the second, is currently being prepared \cite{rie15, lod19, dim24}.
    To this end, the Consultative Committee for Time and Frequency of the International Committee for Weights and Measures has outlined the requirements for a definition of the second based on optical atomic frequency standards in its roadmap towards the redefinition of the second \cite{dim24}.
    Of all the criteria set up in the roadmap, the validation of optical frequency standards was the one with the lowest degree of fulfilment and arguably remains one of the most important ones to be addressed.
    In particular, several comparisons of optical clocks \cite{bel21, hau25, lin25a, icon24, aep26} have revealed significant inconsistencies well above $5 \times 10^{-18}$, the required level of agreement \cite{dim24}.

\begin{figure}[tb]
        \centering
        \includegraphics[width=100mm]{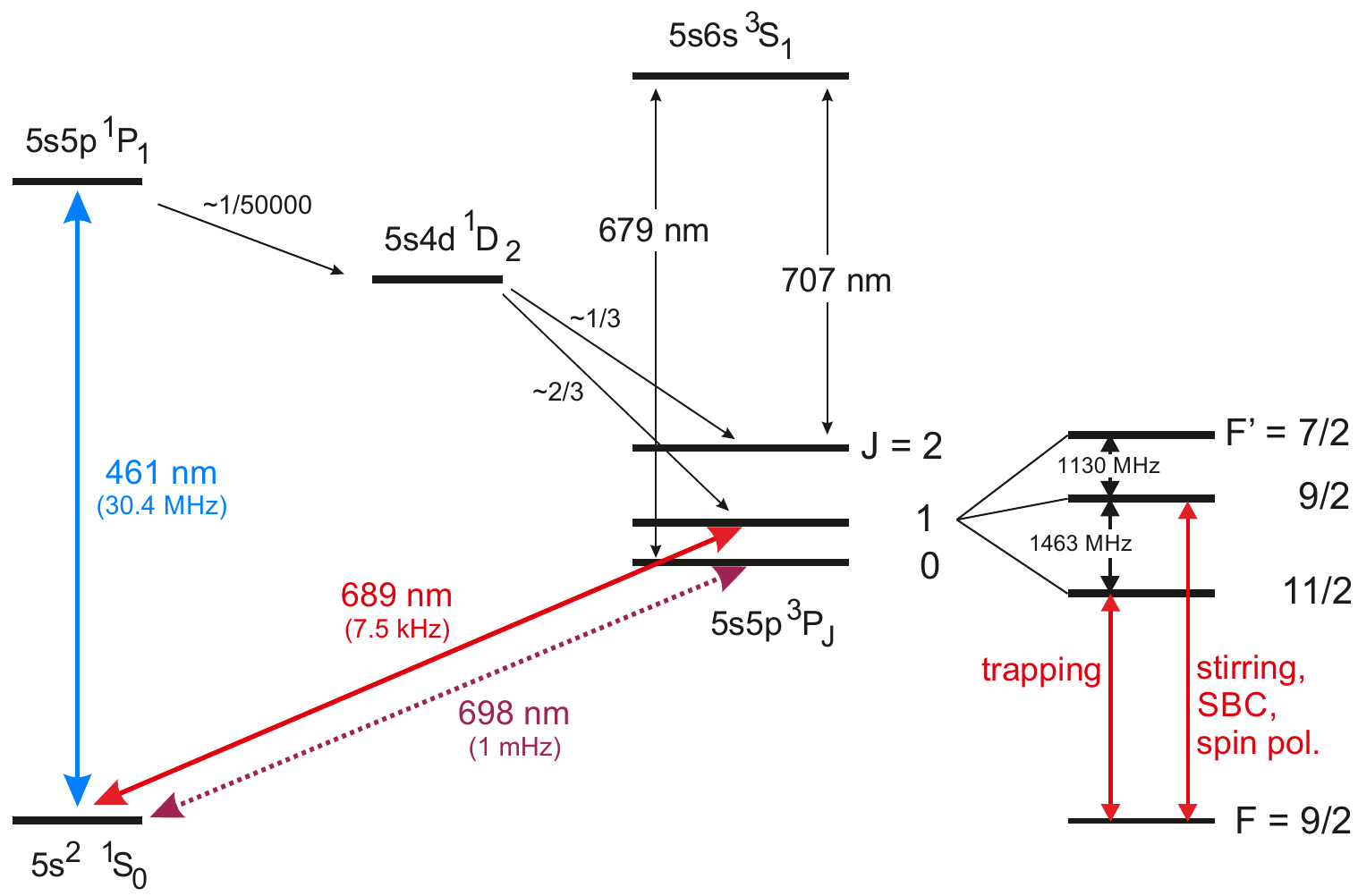}
        \caption{
            Partial electronic level structure of $\species[87]{Sr}{}$ and relevant transitions for first-stage laser cooling (\qty{461}{\nano\metre}), second-stage laser cooling and state preparation (\qty{689}{\nano\metre}), clock interrogation (\qty{698}{\nano\metre}) and repumping (\qty{679}{\nano\metre} \& \qty{707}{\nano\metre}), adapted from \cite{nos25}.
        }
        \label{fig:level}
    \end{figure}

    In this article, we report on the laboratory \Sr optical lattice clock PTB-Sr3 (hereafter Sr3) at the Physikalisch-Technische Bundesanstalt (PTB) and its evaluation with a systematic fractional frequency uncertainty of \num{2.5e-18}.
    We further present findings that explain the frequency biases observed in previous measurements \cite{hau25, lin25a, icon24}, including a frequency shift related to a faulty clock laser.
    Finally, we report measurements of the optical frequency ratio $R = \nu(\mathrm{\textisotopeion[171]{Yb}{+}}, \mathrm{E3}) / \nu({}^{87}\mathrm{Sr})$ between the \qty{429}{\tera\hertz} transition \transition{$\state{3}{P}{0}$}{$\state{1}{S}{0}$} in \Sr (see figure~\ref{fig:level}) and the \qty{642}{\tera\hertz} transition \transition{$\state{2}{F}{7/2} (F=3)$}{$\state{2}{S}{1/2} (F=0)$} in \YbPlus, employing the single-ion clock Yb1E3 \cite{hun16, san19}, and the absolute frequency of the clock transition in \Sr, via the caesium fountain clocks at PTB \cite{wey18}.

    \section{Setup}
    \label{sec:setup}
    While Sr3 reuses some of its predecessor's laser systems, its physics package is an entirely new and re-engineered apparatus.
    It has been designed to support fractional frequency uncertainties below \num{1e-18}, e.g., by preparing and interrogating the atomic sample in a highly homogeneous and -- in the long term -- actively cooled thermal environment.
    In this section, we discuss the design and operation of the new apparatus.

    \subsection{Physics package}
    \label{sec:setup:physics-package}
\begin{figure}
        \centering
        \includegraphics[width=140mm]{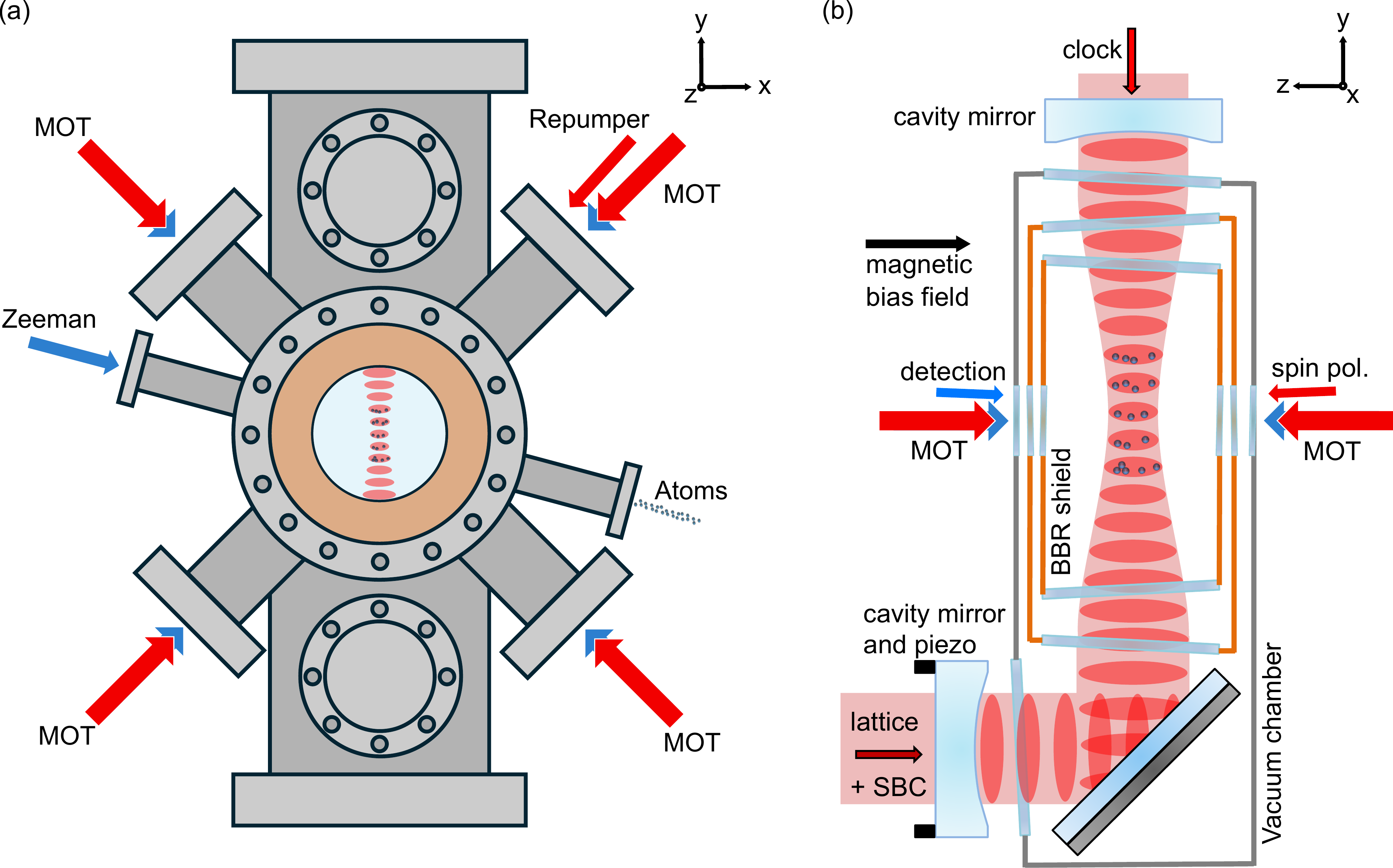}
        \caption{
            Schematic of the vacuum chamber \textbf{(a)} and the lattice enhancement cavity setup \textbf{(b)}.
            The lattice light at \qty{813}{nm} is coupled into the enhancement cavity via the lower cavity mirror.
            The clock light at \qty{698}{nm} coming from above is overlapped with the lattice light to better than \qty{1}{\milli\radian}.
            The trap centre is shielded from external BBR by a two-layered copper heat shield.
        }
        \label{fig:lattice}
    \end{figure}

    The physics package is built around a stainless-steel vacuum chamber (see figure~\ref{fig:lattice}~(a)) that is kept at a pressure around \qty{2e-8}{\pascal} by a \qty{400}{\litre\per\second} ion pump with an integrated titanium sublimation pump.
    The chamber contains two layered, polished heat shields manufactured from oxygen-free high-conductivity copper, which are housed within the vacuum package and rigidly mounted to a single-stage, closed-cycle pulse-tube refrigerator (Thales Cryogenics LPT-9710).
    The system can be operated at arbitrary temperatures from slightly below room temperature to \qty{<80}{\kelvin} by controlling the drive voltage of the refrigerator, or around room temperature when the refrigerator is off.

    Windows provide optical access to the interior of the heat shields.
    The windows are made from borosilicate glass (N-BK7), anti-reflection-coated for the relevant laser wavelengths and contacted to the heat shields using indium wire.
    We have chosen N-BK7 because it blocks blackbody radiation (BBR) better than other commonly used glasses such as fused silica, from the infrared \cite{schott19} to the terahertz regime \cite{naf07a}.
    At each optical access port, a pair of windows is installed in the heat shields in a two-layer configuration, with one window mounted to each layer of shielding (see figure~\ref{fig:lattice}~(b)).
    In cryogenic operation, the outer heat shield and its windows absorb the ambient BBR, thereby shielding the inner layer.
    The outer windows bear most of the total heat load and form hot spots due to their oblate shape and the low thermal conductivity of the glass, contributing significantly to the BBR field inside the outer heat shield.
    The inner layer thus serves to shield the atoms from BBR emitted by the outer layer, including these hotspots.
    This two-layer design creates a highly homogeneous environment at cryogenic temperatures.
    The interior of the inner heat shield is painted with colloidal graphite (Aquadag) to create electrically conductive, highly emissive surfaces.
    
    The heat shields provide optical access along three orthogonal axes for laser cooling, where one axis is oriented horizontally (along the $z$-axis, see figure~\ref{fig:lattice}~(b)) and the other two diagonally (in the $x$-$y$-plane), and along the vertical axis ($y$) for the optical lattice, interrogation and imaging.
    Additional openings in the heat shields along a separate axis are not covered by windows to allow an atomic beam to pass through.
    These have been designed to be blocked by rotating cylindrical shutters in the outer heat shield for interrogation in cryogenic operation.
    The physics package has been designed to allow low-temperature operation without transporting the trapped atoms, in contrast to other designs \cite{ush15, nos25}.

    We have demonstrated operation of the clock both during cooling and at the final desired cryogenic temperatures \cite{sch22b}, but concentrate on room-temperature operation in this article.
    Here, the heat shields still create a thermal environment that is both highly homogeneous and decoupled from the environment.

    \subsection{Experiment sequence}
    \label{sec:setup:exp-sequence}
    In this section, we summarise the preparation, interrogation, and state read-out of the atomic sample and discuss notable features.
    An extended discussion can be found in Ref.~\cite{sch22b}.

    \subsubsection{Laser cooling}
    \label{sec:setup:exp-sequence:laser-cooling}
    A collimated beam of strontium atoms is emitted by an oven typically operated at a temperature between \qty{750}{\kelvin} and \qty{770}{\kelvin}.
    It is situated in a separate section of the vacuum system, which is pumped by a \qty{45}{\litre\per\second} ion pump and separated from the main chamber by a differential pumping stage.

    \paragraph{Zeeman slower and first-stage MOT}
    Atoms in the beam are Zeeman-decelerated and subsequently captured in a magneto-optical trap (MOT). 
    The Zeeman slower and first-stage MOT both operate on the strong $\dtransition{\state{1}{P}{1}}{\state{1}{S}{0}}$ transition at \qty{461}{\nm} (see figure~\ref{fig:level}).
    The respective magnetic fields are generated by a coil wound around the slower tube and a pair of re-entrant coils \cite{kol17}.
    The MOT coils are configured to produce a magnetic quadrupole field with an axial gradient of about \qty{0.5}{\tesla\per\meter} during this stage.
    The \qty{461}{\nm} laser beams are derived from two external-cavity diode lasers (ECDLs, Toptica DL Pro HP):
    The first laser is frequency-stabilised to a stable reference resonator and produces the MOT beams as well as other, low-power beams, e.g., for fluorescence detection.
    The second laser is frequency-stabilised to the first with a variable frequency offset and generates the Zeeman slowing beam.

    Two more laser beams repump atoms from the metastable states, $\state{3}{P}{2}$ and $\state{3}{P}{0}$, using the dipole-allowed transitions to the intermediate state $\state{3}{S}{1}$ at wavelengths near \qty{707}{\nano\meter} and \qty{679}{\nano\meter}, respectively.
    These beams are generated by two ECDLs, delivered to the physics package through a single fibre and injected along one of the diagonal MOT axes.
    The lasers' frequencies are modulated by several gigahertz via the tuning voltages of their piezo-mounted gratings and tuned manually to cover the respective transition and, where applicable, its hyperfine structure.

    \paragraph{Second-stage MOT}
    The laser-cooled atoms are subsequently transferred into a second-stage MOT operating on the $\dtransition{\state{3}{P}{1}}{\state{1}{S}{0}}$ transition at \qty{689}{\nano\meter}.
    The axial gradient of the magnetic quadrupole field is reduced to about \qty{0.05}{\tesla\per\meter} at this stage.
    We use two separate \qty{689}{\nano\meter} ECDLs (Toptica DL Pro) to address the transition's $\Delta F = 0$ (`stirring') and $\Delta F= +1$ (`trapping') hyperfine components \cite{muk03}.
    The stirring laser is frequency-stabilised to a stable reference cavity \cite{sch19b}, while the trapping laser is phase-locked to the stirring laser with a frequency offset that bridges the hyperfine splitting.
    The trapping and stirring beams of the second-stage MOT are superimposed first with each other and subsequently with the \qty{461}{\nano\meter} beams of the first-stage MOT in a fibre-based coupler array (Evanescent Optics).
    Light derived from the stirring laser is also used for state preparation (see section~\ref{sec:setup:exp-sequence:state-preparation}).

    The second-stage MOT is divided into a broadband phase and a single-frequency phase using similar parameters as described in Ref.~\cite{sch19b}:
    The broadband phase uses frequency modulation by about \qty{1}{\mega\hertz} and relatively high intensities ($\sim \qty{4}{\milli\watt\per\centi\meter\squared}$) of the laser beams to increase the capture velocity and efficiently transfer the trapped atoms from the first-stage MOT, whereas the single-frequency phase uses lower intensities ($\sim \qty{40}{\micro\watt\per\centi\meter\squared}$) and no frequency modulation to reach final temperatures of few microkelvins and transfer the laser-cooled atoms into the optical lattice.
    The frequency modulation is imprinted onto the trapping and stirring laser beams using two separate acousto-optic modulators driven by the same radio frequency (RF) source.

    \subsubsection{Optical lattice trapping}
    \label{sec:setup:exp-sequence:optical-lattice-trapping}
    During the second-stage MOT phase, atoms are loaded into a one-dimensional, vertical optical lattice trap by laser cooling.
    The trap operates near the magic wavelength \cite{kat03} at \qty{813}{\nano\meter} and is kept at a fixed potential depth throughout the laser cooling and trap loading sequence.
    The trap depth during loading is about $174 \Erec$, where $\Erec \approx h \cdot \qty{3.47}{\kilo\hertz}$ is the photon recoil energy at the lattice wavelength.

    The laser light for the optical lattice trap is generated by a titanium:sapphire laser system (M-Squared SolsTiS).
    It produces about \qty{2}{\watt} of light at the trap wavelength, which is then filtered by a holographic volume-Bragg grating with a full width at half maximum of about \qty{60}{\giga\hertz} and delivered to the physics package via a large mode area fibre (Hamamatsu Photonics, LMA-PM-15).
    There, the light is coupled into an out-of-vacuum enhancement resonator with a waist radius of about \qty{130}{\micro\meter} and a finesse of about \num{76} (see figure~\ref{fig:lattice}~(b)).
    The resonator is nearly concentric, where both mirrors have a radius of curvature of \qty{400}{\milli\metre}.
    The resonator's length is stabilised to remain in resonance with the laser frequency via a piezo actuator at the incoupling mirror using the Pound-Drever-Hall technique (PDH) \cite{dre83} with a modulation frequency of \qty{9.75}{\mega\hertz}.
    The frequency of the lattice laser itself is stabilised to an ultrastable reference laser \cite{mat17a} via an optical frequency comb and using a low-bandwidth digital servo.
    The absolute frequency of the lattice laser is reproducible and, for the purposes of optical lattice trapping, long-term stable as the reference laser drifts by less than \qty{10}{\kilo\hertz} over several years.
    The depth of the trapping potential is controlled by an analogue servo loop, which controls the laser power using an acousto-optic modulator located between the laser and the volume-Bragg grating.
    The servo loop receives a time-variable set value from a programmable voltage reference to adjust the lattice depth during state preparation and spectroscopy.

    The titanium:sapphire laser has occasionally been found to operate on two modes separated by about \qty{1.4}{\giga\hertz} when aligned for maximum output power.
    Using the lattice enhancement resonator as a frequency-discriminating element, we typically find about \qty{1}{\percent} of the total power in the side mode in these cases.
    As this would cause lattice light shifts at the \num{e-17} level without the resonator, we attribute the frequency variations observed in previous measurements \cite{sch22b, hau25}, which were indeed performed before installation of the resonator, to spectral impurity of the lattice light.
    The enhancement resonator resolves the issue as it suppresses the relative intensity of the side mode by more than three orders of magnitude and thus reduces the resulting light shift to a negligible level ($<\num{e-20}$).
    Nevertheless, we take care to keep the laser system aligned such that the side mode is suppressed, using a high-bandwidth avalanche photodiode (Menlo Systems, APD210) to monitor the laser for multi-mode operation.

    \subsubsection{State preparation}
    \label{sec:setup:exp-sequence:state-preparation}
    Once the second-stage MOT has been turned off, we reverse the current direction in one of the MOT coils to  generate a bias magnetic field of initially about \qty{15}{\micro\tesla}, which also defines the quantisation axis, throughout the remainder of the sequence.
    
    The axial motion of the atoms confined in the optical lattice is further reduced by resolved sideband cooling (`SBC' in figure~\ref{fig:level}) on the $\dtransition{\state{3}{P}{1}}{\state{1}{S}{0}}$ ($\Delta F = 0$) transition, where the beam is injected approximately collinearly with the optical lattice beam.
    Subsequently, the atoms are optically pumped into either stretched magnetic substate, $m_F = \pm 9/2$, by another circularly polarised laser beam, using the same electronic transition (`spin polarisation').
    We use a liquid crystal wave plate to conditionally rotate the linear polarisation such that it aligns with either axis of the polarisation-maintaining fibre that delivers the light to the physics package.
    A quarter-wave plate after the fibre then transforms the polarisation from linear to right- or left-handed circular at the physics package.
    However, the light is not purely $\sigma^+$ or $\sigma^-$ polarised as the  beam travels at a shallow angle with respect to the quantisation axis.
    
    Next, we remove any atoms that are not in the target magnetic substate ($m_F = \pm 9/2$).
    In order to do so, we selectively transfer atoms in the target substate to the $\state{3}{P}{0}$ state using a $\pi$-pulse from the \qty{698}{\nano\meter} interrogation laser (see section~\ref{sec:setup:exp-sequence:interrogation}) for shelving.
    To this end, we apply a bias field of \qty{118}{\micro\tesla} to split the $\Delta m_F=0$ transitions and address the correct one by tuning the interrogation laser beam's frequency.
    The beam's intensity is higher than during spectroscopy to reduce the sensitivity to laser frequency offsets, resulting in typical pulse durations around \qty{160}{\milli\second}.
    The magnetic bias field is subsequently reduced to about \qty{59}{\micro\tesla}, which is the typical value used during clock interrogation.
    Any atoms that remain in the ground state are removed by a resonant pulse from the fluorescence detection beam (see section~\ref{sec:setup:exp-sequence:state read-out}) on the $\dtransition{\state{1}{P}{1}}{\state{1}{S}{0}}$ transition.

    Finally, the potential depth of the optical lattice is reduced to about $29 \Erec$ for about \qty{40}{\milli\second} to remove atoms from excited axial and radial vibrational states (`spilling').
    Typically, atoms with axial quantum numbers $n_z > 2$ are removed, with \qty{80}{\percent} or more of the remaining atoms occupying the axial ground state ($n_z=0$).
    The trap depth is then ramped to the value that is used during interrogation (see section~\ref{sec:setup:exp-sequence:interrogation}).
    
    \subsubsection{Interrogation}
    \label{sec:setup:exp-sequence:interrogation}
    The laser used to interrogate the $\transition{\state{3}{P}{0}}{\state{1}{S}{0}}$ clock transition near \qty{698}{\nano\meter} is pre-stabilised to an ultra-low expansion glass resonator \cite{hae15a}, but receives its short-term frequency stability from a cryogenic ultrastable silicon resonator near \qty{1.5}{\micro\metre} \cite{mat17a} by stability transfer via a frequency comb.
    We note that the \qty{698}{\nano\meter} laser source has been exchanged recently (see section~\ref{sec:inconsistencies}).
    The interrogation laser light is path length--stabilised \cite{fal12} and delivered to the physics package by an optical fibre.
    It is injected from the top down (see figure~\ref{fig:lattice}~(b)) as a collimated beam with an $1/e^2$ radius of about \qty{0.6}{\milli\meter}.
    The reference mirror of the path length stabilisation (PLS) and the outcoupling mirror of the lattice's enhancement resonator are mounted in a single cage assembly to rigidly couple them and minimise differential phase fluctuations between the lattice and interrogation beams.
    We interrogate the $\Delta m_F=0$ clock transition from the target magnetic substate, $m_F = \pm 9/2$, by driving the atoms shelved in the excited clock state, $\state{3}{P}{0}$, back to the ground state, $\state{1}{S}{0}$.
    Here, we use Rabi spectroscopy with a detuned $\pi$ pulse (see section~\ref{sec:setup:servo}).
    The pulse duration is typically between \qty{0.5}{\second} and \qty{1.5}{\second}, because servo errors increase for longer durations (see section~\ref{sec:sys-freq-shifts:servo}), while the frequency stability does not improve \cite{wes10a} (or even degrades) due to aliasing of laser frequency via the Dick effect \cite{dic87}.
    We typically operate the clock with a bias magnetic field of about \qty{59}{\micro\tesla} and trap depths between $29 \Erec$ and $129 \Erec$ during interrogation.

    \subsubsection{State read-out}
    \label{sec:setup:exp-sequence:state read-out}
    We measure the transition fraction by standard, background-corrected fluorescence detection \cite{lud15}.
    The populations of the two states and the background signal are each determined by collecting the fluorescence induced by a laser pulse on the transition $\transition{\state{1}{P}{1}}{\state{1}{S}{0}}$ on a photomultiplier tube.
    Atoms are repumped from the excited clock state to the ground state between the first and second detection pulse.
    The fluorescence-inducing laser beam is injected at a shallow angle to the quantisation axis and retroreflected; the imaging optics are installed at the bottom of the physics package.

    \subsection{Clock servo}
    \label{sec:setup:servo}
    The frequency of the interrogation laser is stabilised to the transition frequency free of the linear Zeeman shift by sequentially interrogating the target magnetic substates ($m_F = \pm 9/2$) near the low- and high-frequency inflection points of the line shape \cite{lud15}, which results in four interrogations per iteration of the stabilisation loop.
    The necessary frequency shifts to address the magnetic substates and inflection points are applied via the same acousto-optic modulator used to control the intensity of the interrogation laser beam.
    A digital servo loop tracks the centre frequency, the line splitting as a measure of the bias magnetic field, and the frequency drift rate of the ultrastable reference cavity.
    It corrects the frequency of the interrogation laser itself, including a continuous feed-forward frequency sweep to cancel the estimated cavity drift.
    
    Compared to Ref.~\cite{fal11}, the implementation of the frequency sweep in our direct digital synthesisers has been upgraded to better support the lower frequency drift of the ultrastable cryogenic silicon resonator \cite{mat17a}, which is on the order of \qty{100}{\micro\hertz\per\second} at its operating frequency of about \qty{194}{\tera\hertz}.
    The previous implementation was limited by quantisation of the output sweep rate because the frequency tuning word was adjusted at a fixed, relatively slow rate \cite{fal11}.
    Instead of just increasing the update rate, the sweep now uses a variable update rate that is determined by the requested sweep rate, which increases the resolution and reduces discontinuities of the output frequency.
    
    For self-comparisons, two digital servos with different experimental sequences can be interleaved.
    This results in eight interrogations per iteration of both loops.
    We alternate between the two loops after every interrogation \cite{alm15} to minimise the Dick effect \cite{dic87}.

    The tracking oscillator of the PLS from the interrogation laser to the physics package is monitored for cycle slips as described in Ref.~\cite{fal12}.
    Cycle slips are signalled to the digital servo by a transistor-transistor logic signal.
    The servo discards and repeats any interrogation in which a cycle slip is signalled or the detected number of atoms is below a given threshold.

    \subsection{Frequency ratio measurement scheme}
    \label{sec:frequency-ratio-scheme}
    In order to determine the frequency ratio between Sr3 and other oscillators (like optical clocks or the transfer lasers of the optical fibre links to other institutes), we deliver the light of its frequency-stabilised interrogation laser to a frequency comb via polarisation-maintaining, single-mode optical fibre to produce a radio-frequency beat note with the comb.
    Light from a common ultrastable reference laser, which is stabilised to a cryogenic reference cavity \cite{mat17a}, is similarly delivered to the same branch of the frequency comb, producing a beat note with the fundamental light of the comb.
    All optical paths are stabilised from end to end \cite{ben20}.
    We record the frequencies of the beat notes using dead time--free counters, which are synchronised to a pulse-per-second signal derived from the local realisation of the Coordinated Universal Time and operated in phase-averaging ($\Lambda$) mode with a gate time of \qty{1}{\second}.
    Measurements for different oscillators, which use the same scheme, are linked phase-coherently, allowing us to eliminate the common reference laser and determine the oscillators' frequency ratio -- even if they are measured via different frequency combs individually.

    \subsection{Relativistic rate correction}
    \label{sec:rate-shift-correction}
    To facilitate international clock comparisons \cite{rie20} and follow the standard practice for the International Atomic Time (TAI) \cite{cgp18}, we correct the frequency of Sr3 for the relativistic rate shift with respect to the conventional equipotential value $W_0$ \cite{cgp18} of the Earth's gravity potential.
    The atomic reference of Sr3 is situated $\Delta H_{\mathrm{PB02} \rightarrow \mathrm{Sr3}} = \qty{0.703(3)}{\meter}$ above the height reference marker PB02 \cite{rie20}, as determined by geometric levelling.
    Using the known geopotential number of the marker \cite{rie20}, $C_\mathrm{PB02}$, and mean gravity acceleration, $g \approx \qty{9.8125}{\meter\per\second\squared}$, we find a zero-tide \cite{mae21} geopotential number
    \begin{equation}
        C_\mathrm{Sr3}^\mathrm{(ZT)} = C_\mathrm{PB02}^\mathrm{(ZT)} + g \Delta H_{\mathrm{PB02} \rightarrow \mathrm{Sr3}} = \qty{770.73(21)}{\meter\squared\per\second\squared} \mbox{.}
    \end{equation}
    For any measurements performed in 2025 or later and unless noted otherwise, we further include the permanent part of the tidal potential at PTB ($W_\mathrm{T} = \qty{-0.841}{\meter\squared\per\second\squared}$) \cite{ihd08, nos26a}, which results in a mean-tide \cite{mae21} geopotential number
    \begin{equation}
        C_\mathrm{Sr3}^\mathrm{(MT)} = C_\mathrm{Sr3}^\mathrm{(ZT)} - W_\mathrm{T} = \qty{771.57(21)}{\meter\squared\per\second\squared} \mbox{,}
    \end{equation}
    as well as the time-varying component of the potential predicted by a tide model that includes the solid Earth tides, ocean tidal loading, pole tides and length-of-day tides \cite{voi16}.
    The relativistic rate shift thus contributes about \num{2e-18} to the relative measurement uncertainty for international clock comparisons, where the dominant contribution results from the geopotential number of the reference marker, $C_\mathrm{PB02}^\mathrm{(ZT)}$.

    For local comparisons at PTB, the uncertainties of the differential relativistic rate shifts between clocks are at the mid-\num{e-19} level (see section~\ref{sec:optical-frequency-ratio}) as the uncertainty contributions from the respective reference markers to the geopotential numbers of the clocks are fully correlated in good approximation, which leaves the height differences between the clocks and the reference markers as the main sources of uncertainty.
    We note further that the permanent-tide corrections and the time-varying components are the same for all clocks at PTB in good approximation and can therefore be neglected for local comparisons.

    \section{Systematic frequency shifts}
    \label{sec:sys-freq-shifts}
    A number of systematic effects can shift the clock transition frequency and must be taken into account to realise the unperturbed transition frequency of any optical clock.
    For lattice clocks based on the fermionic strontium isotope \Sr, the Stark effect from room temperature BBR typically gives rise to the largest shift of the transition frequency by far,
    while the AC-Stark shift from the optical lattice is one of the most complex effects to be considered.
    We discuss all relevant effects in the following, starting with these two effects.
    Table~\ref{tab:unc:sr} summarises the typical frequency corrections and uncertainty contributions of the systematic effects in Sr3.
    All corrections are applied in post-processing.
    Auxiliary characterisation measurements that are incompatible with simultaneous high-performance clock comparisons are typically performed before and after measurement campaigns or as necessary.

    \begin{table}
        \caption{
            Typical corrections of the clock transition in Sr3 for systematic shifts and their uncertainties.
            All values are given relative to the clock transition frequency.
            \label{tab:unc:sr}
        }
        \begin{center}
            \begin{tabular}{@{}lSS}
                \hline 
                \textrm{Systematic effect}&
                    \multicolumn{1}{c}{\textrm{Correction}}&
                    \multicolumn{1}{c}{\textrm{Uncertainty}}\\
                &
                    \multicolumn{1}{c}{(\num{e-18})}&
                    \multicolumn{1}{c}{(\num{e-18})} \\
                \hline
                Blackbody radiation Stark    & 4774.2  &  1.8  \\
                Lattice light AC Stark       &   -7.0  &  1.5  \\
                DC Stark                     &    5.3  &  0.7  \\
                Quadratic Zeeman             &  191.2  &  0.5  \\
                Background gas collisions    &    3.2  &  0.3  \\
                Cold collisions              &    0.0  &  0.2  \\
                Servo error                  &    0.0  & <0.1  \\
                Interrogation light AC Stark &    0.0  & <0.1  \\
                Tunnelling                   &    0.0  & <0.1  \\
                \hline
                Total                        & 4966.9  & 2.5  \\
                \hline 
            \end{tabular}
        \end{center}
    \end{table}

    \subsection{Stark shift by blackbody radiation}
    \label{sec:sys-freq-shifts:bbr}
    Blackbody radiation shifts the transition frequency of a \Sr optical lattice clock by about \num{5e-15} at room temperature due to the Stark effect.
    This frequency shift is commonly expressed as the sum of a static contribution, which arises from the mean square electric field of the BBR and the differential DC polarisability of the clock transition, and a much smaller dynamic contribution, which takes into account the corrections due to the spectral distribution of BBR and the frequency dependence of the differential atomic polarisability \cite{por06, mid12}.
    In \Sr, the dynamic contribution is dominated almost entirely by the transition $\transition{\state{3}{D}{1}}{\state{3}{P}{0}}$ \cite{saf13}, which has the longest transition wavelength ($\lambda_{\transition{\state{3}{D}{1}}{\state{3}{P}{0}}} \approx \qty{2.6}{\micro\meter}$) of all available electric-dipole (E1) transitions.
    We express the BBR frequency shift as
    \begin{equation}
        \Delta\nu_\mathrm{BBR}(T) = \Delta\nu_\mathrm{stat} \left(\frac{T}{T_0}\right)^4
                                  + \Delta\nu_\mathrm{dyn} \left(\frac{T}{T_0}\right)^6 f(T/T_0)
        \label{eq:bbr-shift}
    \end{equation}
    where $f(T/T_0)$ is a polynomial that accounts for the higher-order terms of the dynamic contribution \cite{nos25}, with $f(1) = 1$.
    We use  $T_0 = \qty{300}{\kelvin}$, $\Delta\nu_\mathrm{stat} = \qty{-2130.23(6)}{\milli\hertz}$ \cite{mid12a} for the static shift coefficient, $\Delta\nu_\mathrm{dyn} = \qty{-153.06(33)}{\milli\hertz}$ \cite{aep24} for the dynamic shift coefficient, and the interpolation function $f$ given in Ref.~\cite{nos25}.
    Contributions from non-E1 transitions are below \num{1e-19} in fractional units \cite{por06} and thus neglected.

    For a \Sr lattice clock operating near room temperature ($T \sim T_0$), the present knowledge of the dynamic shift coefficient $\Delta\nu_\mathrm{dyn}$ limits the determination of the frequency shift $\Delta\nu_\mathrm{BBR}(T)$ via Eq.~(\ref{eq:bbr-shift}) at a fractional uncertainty of about $\num{7e-19}$ \cite{aep24, lu25, yu25}.
    Yet, the temperature $T$ needs to be determined with an uncertainty at the level of \qty{10}{\milli\kelvin} or better to even reach this level of uncertainty.
    This results in very stringent requirements regarding the temperature determination, including the calibration of any temperature sensors used in the process.
    Estimating the temperature of the BBR field experienced by the atoms is often facilitated by enclosing the trapped atoms in a heat shield that provides a thermally homogeneous environment with \cite{ush15, nos25} or without transporting them \cite{bel14, lu25} or by measuring the temperature close to the position of the atoms by radiation thermometry \cite{nic15, yu25}.
    Interrogating the atoms in a cryogenic environment \cite{ush15} both reduces the uncertainty limit set by the atomic coefficients and relaxes the requirements on the temperature measurement greatly as it reduces the frequency shift itself.
    Sr3 will eventually use a cryogenic environment, but its heat shields create a very homogeneous thermal environment even near room temperature.

    Platinum resistance temperature detectors installed at various locations throughout the heat shields provide real-time temperature measurements.
    Four sensors that monitor the inner heat shield are used to determine the BBR shift.
    They are located close to the interface to the outer shield and the pulse-tube refrigerator (top, referred to as I1), the window farthest from that interface (bottom, I3), and the windows that provide optical access for the horizontal MOT beam (middle, I2 and I4).
    The sensors I1 through I3 are attached to the main body of the inner heat shield, which has been manufactured from a single piece of copper, while the remaining sensor, I4, is attached to a detachable panel that carries one of the MOT windows and can be removed to access the interior of the heat shield.
    The interface between the main body and the panel causes additional thermal resistance, which is monitored by the sensor I4 but is mainly relevant in cryogenic operation.
    Further details on the sensor placement are given in Ref.~\cite{sch22b}.
    All sensors have been calibrated with an uncertainty of \qty{6}{\milli\kelvin} near room-temperature by the supplier (Sensing Devices Inc).
    A temperature measurement bridge (Fluke 1586A) records the readings of all active sensors once every minute.
    The bridge's reference resistor is compared to a calibrated external reference resistor at regular intervals.

    While we cannot monitor the temperatures of the windows themselves, we estimate local heating from absorption of laser light (e.g., the optical lattice) by the windows to be negligible.
    Since there are no other heat sources in the inner heat shield, we expect the temperature distribution of the inner heat shield to be governed by the thermal resistance with respect to the interface to the outer heat shield and the pulse-tube refrigerator near room temperature.
    Hence, we estimate the coldest and warmest sensor temperatures, $T_\mathrm{min}$ and $T_\mathrm{max}$, to be representative of the temperature distribution of the inner heat shield as a whole.
    Without further knowledge or modelling, we take the probability distribution of the BBR field's representative temperature to be constant within those bounds and zero otherwise, which results in a mean value of $T = (T_\mathrm{min} + T_\mathrm{max}) / 2$ and an uncertainty of $(T_\mathrm{max} - T_\mathrm{min}) / \sqrt{12}$ \cite{gum08}.
    We further add the calibration uncertainties of the sensors as uncorrelated contributions in quadrature.
    This approximation has been verified for the typical parameters of our system by a Monte Carlo simulation.
    This results in a temperature uncertainty of typically about \qty{15}{\milli\kelvin}.

    We correct the resulting BBR shift further to account for BBR from the oven and BBR from the external environment that enters through the apertures for the atomic beam.
    The transmission of BBR from the external environment through the windows is negligible for room-temperature operation.
    Here, we discuss the former two corrections briefly;
    further details on all three effects are given in Ref.~\cite{sch22b}.

    In order to determine the BBR shift from the atomic oven, we perform a self-comparison, in which a shutter installed near the oven blocks the line of sight from the oven to the heat shield during interrogation for one servo but remains open for the other.
    The shutter also remains open in regular operation to avoid excessive mechanical wear.
    The measured fractional frequency difference between the two positions is \num{-1(12)e-19}.
    By thermal imaging through a zinc selenide window, we confirmed that the oven heats the shutter by no more than about \qty{10}{\kelvin}.
    Since the shutter covers only a small solid angle, this results in a negligible additional BBR shift from the oven when the shutter is closed.
    Therefore, we correct the frequency of the clock for the measured frequency difference when the shutter remains open.
    
    The BBR shift may further be modified by BBR that is emitted by the vacuum chamber or outer heat shield and leaks into the inner shield through the apertures for the atomic beam.
    We estimate the modification of the BBR shift by modelling the spectral-energy flux, where we consider orifices in a spherical cavity for simplicity \cite{mid11}.
    Based on the computer-aided design model and machining tolerances, the geometric solid angle of each aperture is $\Omega / 2 = 4\pi \cdot \num{1.023(51)e-3}$.
    We estimate the emissivity of the inner heat shield's surfaces to be $0.8$ or greater, which increases the effective solid angle by up to one quarter \cite{mid11, abd19}.
    Using no further knowledge or modelling, this results in an estimated effective solid angle of $\Omega_\mathrm{eff} / \Omega = 1.125(72)$ \cite{gum08}.
    The temperature of the vacuum chamber is stabilised by the water cooling loop of the MOT coils, resulting in an estimated external temperature $T_\mathrm{ext} = \qty{293(2)}{\kelvin}$.
    The BBR leakage changes the net frequency shift of the clock transition by
    \begin{equation}
        \Delta\nu_\mathrm{BBR, ext}(T, T_\mathrm{ext}) = \frac{\Omega_\mathrm{eff}}{4\pi} \left[\Delta\nu_\mathrm{BBR}(T_\mathrm{ext}) - \Delta\nu_\mathrm{BBR}(T)\right] \mbox{.}
    \end{equation}
    For room-temperature operation, the uncertainty of $\Delta\nu_\mathrm{BBR, ext}$ is about \num{3e-19}.
    It is dominated by the contribution from the external temperature since the difference term is small ($T \approx T_\mathrm{ext}$). 
    The uncertainty contributions from the effective solid angle are relevant only if the inner shield's temperature differs substantially from the external temperature.
    In cryogenic operation, the uncertainty of $\Delta\nu_\mathrm{BBR, ext}$ reaches the \num{e-18} level, which highlights the need to block the apertures in this case.

    We apply a constant correction for the BBR shift caused by the oven but a time-resolved correction for the remaining two contributions, which result from the models described above and depend on the inner heat shield's temperature.

    \subsection{AC--Stark shift by optical lattice light}
    \label{sec:sys-freq-shifts:lattice}
    Operating the optical lattice near a magic wavelength, i.e., a wavelength at which the (scalar) E1 polarisabilities of the two clock states are equal, is a key concept of optical lattice clocks \cite{kat03}.
    Yet, controlling the lattice light shift, i.e., the frequency shift that the clock transition experiences due to the perturbation of the clock states by the optical lattice light field via the AC--Stark effect, at the \num{e-18} level or better requires taking into account a variety of small, often higher-order effects.
    This has motivated the development of more detailed and accurate models \cite{kat15, bro17, bel20} for the lattice light shift and driven investigations into the relevant atomic parameters \cite{doe23, aep24, jia26b}.

    As discussed in section~\ref{sec:setup:exp-sequence:optical-lattice-trapping}, the optical lattice of Sr3 operates near the commonly used magic wavelength at about \qty{813}{\nano\meter} and employs an enhancement resonator.
    The frequency degeneracy of the resonator's polarisation eigenmodes is lifted by reflection from the redirecting mirror within the resonator (see figure~\ref{fig:lattice}~(b)), with a splitting of about \qty{5}{\mega\hertz} at a free spectral range of about \qty{200}{\mega\hertz}.
    We typically align the input polarisation of the lattice light to the $y$-$z$-plane (figure~\ref{fig:lattice}) and tune the resonator length to select the corresponding polarisation eigenmode of the resonator.
    The bias magnetic field is oriented parallel to the $z$-axis.
    We observe vector light shifts that vary by a few \qty{100}{\milli\hertz} across the range of accessible lattice trap depths and a slightly higher zero-crossing frequency of the combined scalar and tensor E1 polarisability differences than in other systems with similar geometry like our transportable clock \cite{nos25}.
    While this indicates that the polarisation state of the lattice light in the trapping region deviates from the target geometry, it does not compromise operation of the clock nor control of the systematic frequency shifts.
    The vector light shift is proportional to the magnetic quantum number, $m_F$, and thus rejected by the clock servo (see section~\ref{sec:setup:servo}).
    We monitor the zero-crossing frequency closely during operation of the clock by measuring the differential light shift between different lattice depths in self-comparisons, which is stable at a level $<\num{1e-18}$ over periods of more than one month.

    We calibrate the trap depths and estimate the parameters of the vibrational state distributions of the atoms in the trap using sideband spectroscopy \cite{bla09a}.
    The radial temperature and fraction of atoms in excited axial vibrational states are typically $T_\rho \sim \qty{4}{\micro\kelvin}$ (at the loading trap depth) and $p(n_z>0) \approx 0.2$, respectively.
    The latter corresponds roughly to an axial temperature $T_z \lesssim \qty{4}{\micro\kelvin}$.

    Our lattice light shift model is based on the non-reduced model of the state-dependent light shifts from Ref.~\cite{bro17}, which accounts for hyperpolarisability, electric-quadrupole (E2) and magnetic-dipole (M1) polarisabilities, for the anharmonicity of the trapping potential using a perturbative approach, and for the transverse confinement.
    Regarding the differential atomic polarisabilities, we use the value reported in Ref.~\cite{ush18} for the hyperpolarisability and the values given in Ref.~\cite{vis26} for the E2--M1 polarisability, noting that the latter is the weighted average of the values reported in refs.~\cite{ush18, kim23, jia26b} and that past measurements use the value from Ref.~\cite{ush18}.
    
    We complement the state-dependent light shift model with the following model of the vibrational state distribution:
    The initial distribution of the vibrational states $p(n_\rho, n_z)$ is modelled as a thermal distribution at the loading trap depth, which accounts for the density of radial eigenstates for each $n_z$ in harmonic approximation \cite{bel20} and for the effective trap depth, using the eigenenergies in quartic expansion of the trapping potential and first-order perturbation theory \cite{bla09a}.
    Separate axial and radial temperatures account for the sideband cooling during state preparation, which modifies the axial state distribution.
    Furthermore, the occupation probabilities of vibrational states that are no longer bound during spilling (i.e., at the lowest trap depth) are fixed at zero.
    
    Combining both models, we compute the mean values $\left< n_\rho \right>$, $\left< n_\rho^2 \right>$, $\left< n_z \right>$, $\left< n_z^2 \right>$, and $\left< n_\rho n_z \right>$ that enter into the light shift model \cite{bro17}.
    These are independent of the trap depth during interrogation as long as the trap depth is changed adiabatically.
    Nevertheless, we typically use the sideband spectra measured at the respective interrogation trap depth to account for non-adiabatic transfer.
    The radial temperature is extracted from the sideband spectra and rescaled to the loading trap depth ($T_\rho \propto U^{1/2}$), while the axial temperature is adjusted such that the model reproduces the fraction of atoms found in the ground state of axial motion, $p(n_z=0) = 1 - p(n_z>0)$.
    We include uncertainties of \qty{5}{\percent} and \qty{25}{\percent} for the lattice depths and the atomic temperatures, respectively.

    The detuning of the lattice laser frequency with respect to the zero-crossing frequency, which is the remaining free parameter of the lattice light model, is determined by measuring the differential lattice light shift between different trap depths in self-comparisons.
    For measurement campaigns, we typically combine all lattice light shift measurements that use the same lattice depths and state-preparation sequence and derive a mean value for the campaign.
    Furthermore, we keep track of the correlations between the resulting detuning from the zero-crossing frequency and the other model parameters and take them into account when we evaluate the lattice light shift of the clock.
    Typically, we use lattice trap depths between $29 \Erec$ and $129 \Erec$ (see section~\ref{sec:setup:exp-sequence:interrogation}) for the self-comparisons and set the lattice laser frequency such that the differential light shift is $\delta\nu_\mathrm{lo \rightarrow hi} / \nu \approx \num{1e-18}$, where $\nu$ is the clock transition frequency.
    These parameters result in a low sensitivity of the light shift to the lattice trap depth for both servos.
    They have been chosen because the clock operates in self-comparison mode measuring the differential lattice light shift by default (to monitor the stability of the differential light shift, see above).
    We note that the frequency instability of Sr3 in self-comparison mode is low enough compared to any other available clocks to not degrade clock comparisons.

    Having determined all of its parameters, we use the combined model to derive the lattice light shift of the clock transition frequency.
    The resulting correction typically has a value up to a few \num{e-17} in magnitude and an uncertainty at the level of \num{1.5e-18} in fractional units (see table~\ref{tab:unc:sr} for typical values).

    \subsection{DC--Stark shift by residual electric fields}
    Residual electric fields may result from charges accumulated on dielectric materials or contact potentials and shift the clock transition frequency via the DC--Stark effect.
    While most of the inner heat shield's surface area is electrically conductive (see section~\ref{sec:setup:physics-package}), the optical windows are dielectric and exposed to laser radiation at the various wavelengths.
    In order to characterise the frequency shift caused by any residual electric fields, we have installed a number of electrodes inside the inner heat shield.
    Two aluminium nitride rings are mounted concentric with the optical windows for the horizontal MOT beams and each have four inward-facing silver coated areas, which form the electrodes.
    The electrodes are contacted individually to an electrical feedthrough and usually connected to ground.
    For the characterisation of the residual electric fields, we apply equal but opposite voltages to pairs of opposing electrodes.
    Voltage changes are applied at the start of the experimental sequence.
    The characterisation then consists of a series of self-comparison measurements \cite{sch22b}, in which the voltage applied to one pair at a time is alternated between ground and voltages of typically about \qty{\pm 20}{\volt}.
    Here, we either connect all other pairs to ground or apply voltages of about \qty{\pm 20}{\volt} to one other pair permanently, i.e., for both servos, and connect the rest to ground.
    These measurements allow us to determine the magnitudes of the electric fields generated by the electrode pairs, their relative directions, and the residual electric field vector experienced by the atoms.
    Since the measurements can be evaluated using any three pairs of electrodes, the presence of a fourth pair allows us to check the consistency of the characterisation.
    In fact, such checks have revealed that the effective magnitudes and directions of the electric fields generated by the electrode pairs may change at the level of a few percent or degrees, respectively, over time.
    We attribute this to changes in the position of the trapping region due to different optical alignment and have adjusted the characterisation procedure to include full reevaluations of the electrode parameters when necessary, e.g., after substantial changes to the optical alignment, in addition to more frequent, abbreviated evaluations of the residual electric field only.
    The DC--Stark shift of the clock transition frequency by the net residual electric field is typically less than \num{1e-17} in fractional units.

    Since we characterise the electric fields entirely in terms of the resulting DC--Stark frequency shift, the evaluation is independent of the atomic polarisability.
    We estimate the uncertainty of the frequency correction from the statistical uncertainties of the self-comparison measurements and the residual scatter of the consistency checks.
    This usually results in uncertainties of several \num{e-19}, limited mainly by the statistical measurement uncertainties.

    \subsection{Zeeman shifts}
    The bias magnetic field (see section~\ref{sec:setup:exp-sequence}) causes substantial linear and quadratic Zeeman shifts of the clock transition frequency.
    While averaging the frequencies of the $m_F = \pm9/2$ transitions (see section~\ref{sec:setup:servo}) cancels the linear shift, which is proportional to $m_F$, the quadratic shift, which is proportional to $m_F^2$, remains.
    Nevertheless, the clock servo provides an in-situ measurement of the overall magnetic flux density via the frequency splitting of the $m_F = \pm9/2$ transitions.
    Note that this includes a contribution from the vector lattice light shift \cite{wes11}, which needs to be small -- or corrected for -- to obtain a measurement of the linear Zeeman splitting, $\Delta\nu_{B,1}$.
    This measurement can then be used to determine the quadratic Zeeman shift using
    \begin{equation}
        \Delta\nu_{B,2} = \xi \Delta\nu_{B,1}^2 \mbox{.}
    \end{equation}
    The atomic parameter $\xi$ can be determined by self-comparisons between different bias fields;
    we use the value reported in Ref.~\cite{bot19}.

    The frequency shift is about \num{-1.9e-16} at the chosen bias magnetic field.
    We currently apply a single quadratic Zeeman shift correction per run.
    This is sufficient to account for slow variations, which we attribute to changes in the background magnetic field.
    We assign a relative uncertainty of \num{1e-3} to the estimated linear Zeeman splitting, which covers these variations as well as the vector lattice shift.
    This results in an uncertainty of about \num{4.5e-19} for the quadratic shift.
    The biases and uncertainty contributions from magnetic field drift or flicker noise \cite{lin23} via the first- and second-order Zeeman effect are covered by the statistical uncertainty or negligible at this level of uncertainty.

    \subsection{Collisions with the background gas}
    Collisions between trapped cold atoms and the background gas cause a frequency shift of the clock transition \cite{gib13}.
    We have verified that the background gas in Sr3 consists predominantly of hydrogen, using a mass spectrometer (Pfeiffer Vacuum, PrismaPro) attached to the vacuum chamber.
    The frequency shift due to these collisions is thus given by
    \begin{equation}
        \Delta\nu_\mathrm{bgc} / \nu = \zeta \Gamma_\mathrm{bg}
    \end{equation}
    where $\Gamma_\mathrm{bg}$ is the collision rate and $\zeta$ is an effective atomic coefficient for cold collisions of \Sr atoms and hydrogen.
    We use the value reported in Ref.~\cite{alv19}, $\zeta = \qty{-30(3)e-18}{\second}$.
    In order to infer the collision rate, we measure the lifetime of either ground state atoms trapped in the optical lattice or atoms in the metastable state $\state{3}{P}{2}$ trapped in the strong magnetic quadrupole field as used during the first-stage MOT.
    The observed lifetime in the magnetic trap is typically about \qty{9}{\second} but varies as the titanium layers generated by the sublimation pump are saturated and refreshed.
    The lifetime in the optical lattice is slightly smaller by about \qty{1.5}{\second}, which indicates additional loss mechanisms that are induced by the lattice rather than the background gas.
    Hence, we treat the observed magnetic trap lifetime as an estimate of $\Gamma_\mathrm{bg}$.
    This results in an estimated fractional frequency shift of typically \num{-3.2(3)e-18}.
    The uncertainty is currently dominated by the uncertainty of the atomic coefficient $\zeta$.

    \subsection{Collisions between trapped cold atoms}
    \label{sec:sys-freq-shifts:cold-collisions}
    Spin polarisation of the atomic ensemble in either stretched magnetic substate, $m_F = \pm 9/2$, greatly reduces frequency shifts by cold collisions between trapped atoms due to the Pauli exclusion principle.
    Nevertheless, frequency shifts may occur due to residual $s$-wave collisions enabled by experimental imperfections or $p$-wave collisions \cite{cam09, lem11}.
    Off-site $s$-wave interactions \cite{aep22} are negligible for the lattice depths used in Sr3.
    The resulting frequency shifts are proportional to the atomic density.

    The frequency shift due to cold collisions is often characterised by varying the number of trapped atoms \cite{let13}, assuming that the atomic density and the number of trapped atoms are proportional.
    We use a different approach for Sr3 and control the atomic density directly using rapid adiabatic passage on the clock transition $\transition{\state{3}{P}{0}}{\state{1}{S}{0}}$ and subsequent state-selective atom removal.
    A similar approach is used in fountain microwave clocks \cite{per02}.
    Adiabatic passage as a state transfer technique is renowned for its robustness against parameter variations \cite{vit01}.
    Notably, this applies not only to full passage but also to half passage, which stops on resonance at an equal superposition and is robust against variations in the atom--light coupling strength \cite{bat07}.
    Because the Rabi frequency experienced by an atom depends not only on the intensity of the light field but also on its vibrational state in the trap \cite{win79, lei03}, half passage is particularly suitable in our case.
    It allows transferring all atoms in the trap to a different electronic state with the same, well known probability and without modifying their motional states.
    Using the clock transition, the frequency of the coupling laser beam can easily be controlled well enough to keep any residual frequency detuning negligible.
    Following the half passage, a laser pulse on the $\dtransition{\state{1}{P}{1}}{\state{1}{S}{0}}$ transition projects the atoms into either electronic state and removes atoms in the electronic ground state from the trap by radiative heating, thereby mapping the state transfer into a reduction of the atomic density.
    
    In order to boost the available laser power, we derive the coupling laser beam from a separate \qty{698}{\nano\meter} laser, which is phase-stabilised to the clock laser \cite{gus26}, and superimpose the beam with the interrogation laser beam at the physics package.
    A programmable software-defined RF generator (Red Pitaya) controls the power and frequency of the coupling beam via an acousto-optic modulator and creates the pulses for adiabatic passage.
    For half passage, we use the first half of a Blackman pulse \cite{kas92a, per02} in amplitude but use a simplified linear frequency sweep, which stops on resonance.
    A typical pulse has a duration of \qty{100}{\milli\second} and an initial detuning of \qty{500}{\hertz}.
    Numerical simulations for these parameters show that the state transfer probability changes by less than \num{1e-4} for variations of the Rabi frequency up to a factor of two and by about \qty{1.2e-3}{\per\hertz} if the sweeps ends off resonance.

    We measure the frequency shift due to cold collisions by a self-comparison between full and half density, deriving a zero-compatible fractional frequency shift of \num{0(2)e-19} at full density for typical operating conditions.

    \subsection{Servo errors}\label{sec:sys-freq-shifts:servo}
    The clock servo is first-order insensitive to the frequency drift of the interrogation laser's reference cavity due to the feed-forward drift correction (see section~\ref{sec:setup:servo}).
    The remaining servo error is typically dominated by the second-order term \cite{fal11}
    \begin{equation}
        \Delta\nu_{\mathrm{srv},2} = \ddot{\nu}_\mathrm{cav} \frac{\nu}{\nu_\mathrm{cav}} \frac{\tau_\mathrm{cycle}^2}{\beta} \mbox{,}
    \end{equation}
    which depends on the second derivative of the cavity frequency, $\nu_\mathrm{cav}$, the time between corrections, $\tau_\mathrm{cycle}$, and the gain of the drift rate updates, $\beta$.
    Servo errors caused by transient changes of the drift rate may be suppressed efficiently by averaging, but the net error is susceptible to gaps in coverage.
    We note that $\nu_\mathrm{cav}$ refers to the frequency of the laser coupled into the cavity, which may differ from the atomic transition frequency, $\nu$.

    For the ultrastable silicon resonator ($\nu_\mathrm{cav} \approx \qty{194}{\tera\hertz}$) \cite{mat17a}, we derive an upper bound $\left| \ddot{\nu}_\mathrm{cav} \right| < \qty{10}{\nano\hertz\per\second\squared}$ based on the observed changes of the linear cavity drift at time scales of about half an hour and longer.
    Changes of the drift rate that are faster than this are unlikely to cause net servo errors of the average clock frequency.
    Because the time between corrections is usually quite long in Sr3 ($\tau_\mathrm{cycle} \approx \qty{14}{\second}$ in self-comparison mode), we use a relatively high drift gain ($\beta = 0.1$) to keep the servo time constant on the order of \qty{100}{\second}, which is short enough to match rapid changes of the drift rate.
    While this leads to slightly increased noise of the drift rate correction, it results in a small servo error of $\num{0(5)e-20}$.

    \subsection{Interrogation light}

    \subsubsection{AC--Stark effect}
    The interrogation laser beam causes an AC--Stark shift of the clock transition frequency by coupling the clock states to other electronic states.
    While the beam's intensity is low, the differential polarisability is much larger than for the optical lattice light, since the clock transition is far from any magic wavelength.
    The differential light shift coefficient is about \qty{-28}{\hertz\per\watt\centi\meter\squared} \cite{hob16a} and results mainly from E1-allowed transitions.
    We estimate the intensity of the beam to be about \qty{0.2}{\micro\watt\per\centi\meter\squared} for a $\pi$-pulse duration of typically \qty{950}{\milli\second}, using the lifetime of the excited clock state \cite{mun21}.
    This results in a negligible light shift of \num{-1(1)e-20}, where we conservatively assign an uncertainty equal to the expected magnitude of the shift.

    \subsubsection{Line pulling}
    Driving other components of the clock transition than the ones between the magnetic sublevels $m_F = m_F^\prime = \pm9/2$ results in line pulling of the observed clock transition frequency.
    This occurs if magnetic sublevels other than the target one, $m_F = \pm9/2$, are occupied due to imperfect spin purification during state preparation (see section~\ref{sec:setup:exp-sequence:state-preparation}), which may result in transitions $m_F=\pm7/2 \rightarrow m_F^\prime=\pm7/2$, for instance.
    It may further occur if the interrogation laser beam is not perfectly $\pi$-polarised (see section~\ref{sec:setup:exp-sequence:interrogation}), which results in transitions $m_F = \pm9/2 \rightarrow m_F^\prime = \pm7/2$.
    We treat the case of impure laser polarisation by considering a coherently driven three-level system \cite{fal14}.
    In Sr3, the resonant excitation probability of all other magnetic substate transitions is suppressed by two orders of magnitude or better with respect to the target transition based on scans of the interrogation laser frequency.
    The effect is negligible because the frequency splitting of the magnetic sublevel transitions by the linear Zeeman effect is much larger than their Rabi line width, limiting the frequency shift by line pulling to the order of \num{e-20} for typical bias magnetic fields and interrogation pulse durations.

    \subsubsection{First-order Doppler effect}
    Changes in the optical path length from the interrogation laser system to the atoms may cause a first-order Doppler shift of the observed clock transition frequency.
    The effects of transient phase chirps during switching of the PLS to the physics package and heating of the acousto-optic modulator \cite{fal12, fal14} are largely the same as evaluated for our earlier clock Sr1 \cite{sch20d}, since the optical distribution remained largely the same and similar interrogation pulse durations are used.

    Phase fluctuations from the uncompensated optical path between end mirrors of the interrogation laser's PLS and the lattice's enhancement resonator (see section~\ref{sec:setup:exp-sequence:interrogation}) neither degrade the clock's frequency stability substantially nor cause relevant systematic frequency shifts at the present level of uncertainty.

    \subsection{Other effects}
    \subsubsection{Other laser light}
    All laser beams other than the lattice and interrogation laser are blocked by mechanical shutters during interrogation to avoid any additional AC--Stark shifts of the clock transition frequency.
    We have verified that frequency shifts due to residual laser light are negligible by self-comparisons in which we varied an individual laser's attenuation for one servo, e.g., by not switching off an acousto-optic modulator or by closing a secondary mechanical shutter.

    \subsubsection{Tunnelling}
    As for most optical lattice clocks that use a vertically oriented optical lattice, tunnelling of atoms between lattice sites is negligible for Sr3.
    The frequency shifts arising from off-resonant excitation of Wannier-Stark sidebands are on the order of \cite{lem05}
    \begin{equation}
        \Delta\nu_\mathrm{nnt} = \Omega_0 \Omega_1 / \Delta_g \mbox{.}
    \end{equation}
    Here, $\Omega_i$ are the Rabi frequencies of the carrier ($i=0$) and first Wannier-Stark sideband ($i=1$), while $\Delta_g$ is the frequency splitting between the carrier and sideband.
    The latter mainly results from the difference in gravitational potential energy between adjacent lattice sites, which is about \qty{866}{\hertz} for a strontium lattice clock with a lattice near \qty{813}{\nano\meter}.
    This limits the magnitude of the fractional frequency shift to less than \num{1e-21} in our case.

\section{Asymmetry of the excitation spectrum}
    \label{sec:inconsistencies}
    \begin{figure}
        \centering
        \includegraphics[width=80mm]{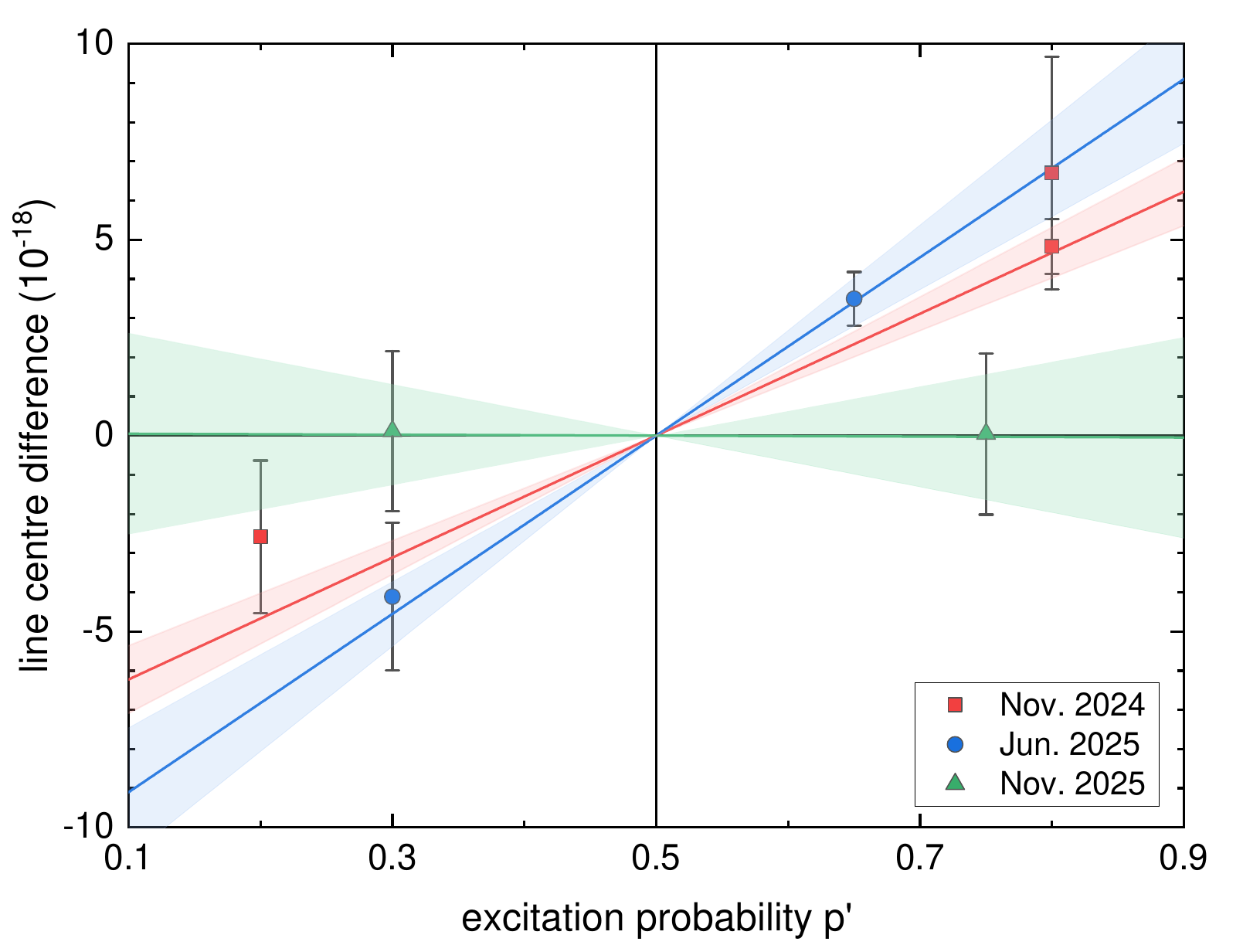}
        \caption{
            Asymmetry of the excitation spectra observed in Sr3 for different laser sources.
            The fractional frequency difference between clock servos operating at mean transition probabilities of $p'$ and $p \approx 0.5$ is shown for three measurements using two different laser sources.
            The measurements in late 2024 (red) and mid 2025 (blue) use the same home-built ECDL;
            the measurement in late 2025 (green) uses a commercial ECDL.
            Error bars indicate the uncertainties of the self-comparison measurements.
            The solid lines and shaded areas indicate the best fits of a proportional model (as a simple empirical model) and the standard uncertainty of the proportionality constant.
            We note that the difference between the first two measurements may be due to different probe times (late 2024: \qty{620}{\milli\second}, mid 2025: \qty{680}{\milli\second}, late 2025: \qty{548}{\milli\second}), as we expect higher sensitivity at longer probe times due to the reduced line width (see the discussion in the main text).
        }
        \label{fig:line-shape-asymmetry}
    \end{figure}
    We observed an asymmetric spectrum of the atomic excitation by the clock laser light in several measurements:
    Figure~\ref{fig:line-shape-asymmetry} shows the results of self-comparisons that measure the frequency difference between two clock servos operating with different frequency modulations $\delta\nu$ around the lock point, thus at different transition probabilities.
    Three sets of measurements have been carried out over a period of one year.
    In the first two, we find fractional differences of several \num{e-18} when changing the transition probability by about $1/4$, whereas the last measurement shows no significant dependence on the transition probability.

    The asymmetry observed in the first two sets of measurements is particularly concerning as any atomic clock that stabilises the frequency $\nu$ of its local oscillator to the atomic transition frequency by equalising the transition probabilities $p(\nu_\pm)$ at two frequencies $\nu_\pm = \nu_\mathrm{L} \pm \delta\nu$ inherently relies on the symmetry of the excitation spectrum to avoid introducing a frequency bias.
    An asymmetric excitation spectrum may be the result of line pulling due to the interrogation light or of systematic effects that shift the energy levels of individual atoms inhomogeneously, e.g., cold collisions and optical lattice light shifts.
    However, the evaluation of systematic effects in the previous section provides no explanation of the observed asymmetry shown in figure~\ref{fig:line-shape-asymmetry}.
    These observations thus suggest the presence of an unidentified systematic effect in the first two sets of measurements.

    Between the second and third set of measurements, the laser source of the interrogation laser system was exchanged:
    Before, we used a home-built diode laser with an interference filter--stabilised external cavity in a cat's-eye configuration, whereas we used a commercial ECDL (Toptica DL Pro and DLC Pro) -- using the same electronics for frequency stabilisation -- during the last set of measurements.
    As this was the main difference, we attribute the asymmetry to the home-built laser source.
    
\begin{figure}
        \centering
        \includegraphics[width=150mm]{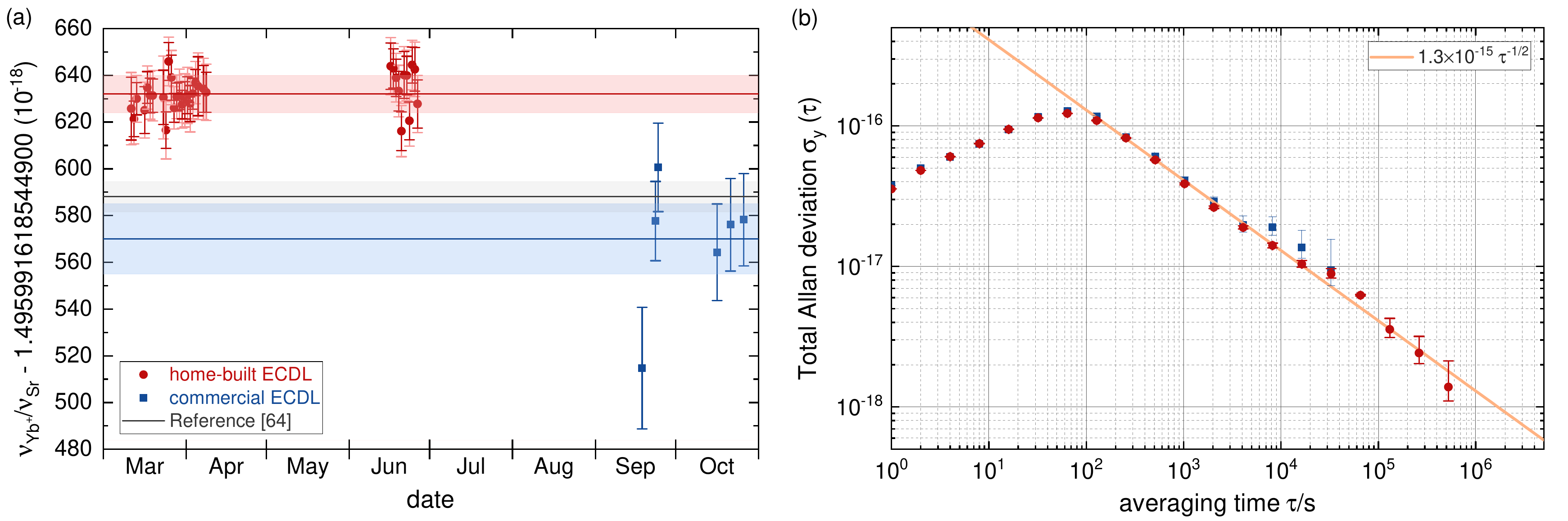}
        \caption{
            Results of the clock comparison campaigns between Sr3 and Yb1E3 at PTB using the home-built (March -- June 2025) and commercial (from September 2025) interrogation laser source, respectively.
            \textbf{(a)}
            Daily mean values of the frequency ratios.
            Dark (light) error bars indicate the combined (statistical) uncertainty.
            For the measurements with the commercial laser source (blue), no statistical uncertainties are given as the systematic uncertainties are dominated by statistical contributions (see main text).
            The horizontal lines indicate the mean value observed with the home-built (red) and commercial (blue) laser source, the shaded regions their combined uncertainties.
            The currently best determination from Ref.~\cite{vis26} and its uncertainty (grey) are shown for reference.
            \textbf{(b)}
            Total Allan deviation of the measurements using the home-built (red) and commercial (blue) laser source.
            The solid orange line indicates the typical long-term instability of the comparison.
        }
        \label{fig:ratio}
    \end{figure}

    This attribution is further corroborated by a change in the observed frequency ratio with respect to the ion clock Yb1E3 \cite{san19}:
    As shown in figure~\ref{fig:ratio}~(a), we observed $R_\mathrm{laser 1} = \num{1.495991618544900632(8)}$ and $R_\mathrm{laser 2} = \num{1.495991618544900570(15)}$ before (laser 1) and after (laser 2) exchanging the laser source, respectively, which differ by more than the stated combined statistical and systematic uncertainties.
    The frequency ratio was stable within the evaluated uncertainties during each period: 
    We find no deviation of the Allan deviation from white frequency noise behaviour (see figure~\ref{fig:ratio}~(b));
    the mean frequency ratios observed in March/April $R_\mathrm{MA}$ and in June $R_\mathrm{J}$ agree with each other within the measurement uncertainty;
    there is no significant indication for excess scatter via the reduced $\chi^2$-values of the daily means  \cite{moh00}, with $\chi_\mathrm{red,\,a}^2 = 0.86$ and $\chi_\mathrm{red,\,c}^2 = 1.5$ for the measurements before and after August 2025, respectively.
    Here, the reduced $\chi^2$-values have been computed with respect to the statistical and combined uncertainties, respectively.
    We use the combined uncertainties for the later period because an impending shutdown of the building housing Sr3 and other infrastructure severely limited the number of measurements and our ability to monitor systematic shifts, resulting in increased systematic uncertainties that are often dominated by statistical contributions from the characterisation of the optical lattice light shift and almost entirely uncorrelated systematic biases between the six days shown in figure~\ref{fig:ratio}~(a) for this period.
    The observed fractional change of the frequency ratio between June and September 2025 is given approximately by $(R_\mathrm{laser 2} - R_\mathrm{laser 1})/ R$ and amounts to \num{-41(12)e-18}.
    Here, the uncertainty is dominated by the above-mentioned increased systematic uncertainty of $R_\mathrm{laser 2}$.
    Although the measurements in March/April and June 2025, $R_\mathrm{MA}$ and $R_\mathrm{J}$, agree within their uncertainty, we include their difference $\left|R_\mathrm{J} - R_\mathrm{MA}\right| = \num{5e-18}$ as an additional uncertainty contribution to account for possible variations of the clock laser--induced frequency bias that are unresolvable at the above-mentioned measurement uncertainties.
    
    The clock laser can cause a systematic bias if the atomic reference and the optical frequency ratio measurement at the comb observe different laser frequencies, e.g., by a frequency sideband detuned from the carrier by less than the Fourier-limited line width of the interrogation pulse, where both components interact with the atoms, but the frequency counter rejects the sideband, e.g., by saturation of an RF amplifier, and only observes the carrier.
    A sideband with an amplitude of \qty{4}{\percent} relative to the carrier and detuned by half the line width approximately reproduces our observations.
    This model also suggests that the asymmetry increases as the line width is reduced, qualitatively matching our observations for different interrogation times.
    In particular, even a model as simple as this explains how the frequency shift can be considerably larger than the frequency difference of apparent line centres between locking at different excitation probabilities $p$, as shown in figure~\ref{fig:line-shape-asymmetry}.
    A laser spectrum with asymmetric sidebands could be caused by the PDH laser stabilisation that acts on the laser current, which can lead to correlated phase and amplitude modulations.

    Our observations strongly suggest both the asymmetry and the associated frequency bias were caused by the home-built laser source and that they are not present for the commercial laser source.
    Noting that all other consistency checks produced null results, we conclude that Sr3 is no longer subject to frequency shifts that are undetected or uncontrolled beyond their evaluated uncertainty.
    Therefore, the frequency ratio measurements shown in figure~\ref{fig:ratio}~(a) can be used to
    correct the frequency bias caused by the home-built laser source, e.g., to measure the absolute frequency of Sr3 (see section~\ref{sec:absolute-frequency}).

    \section{Optical frequency ratio measurement}
    \label{sec:optical-frequency-ratio}
    As we have discussed in section~\ref{sec:inconsistencies}, the measurements performed after August 2025 (see figure~\ref{fig:ratio}) are free of uncontrolled systematic frequency shifts and thus can be used to determine the unperturbed frequency ratio $R$ of the \textsuperscript{171}Yb\textsuperscript{+}(E3) and \textsuperscript{87}Sr clock transitions.
    Because we were only concerned with variations of this ratio above, the relativistic rate shift between the clocks was corrected, but not discussed in detail until now.
    We determine this shift from geometric levelling between the atomic references via the local height reference markers, finding a value of $\Delta R_\mathrm{RRS} / R = (C_\mathrm{Yb1E3}^\mathrm{(ZT)} - C_\mathrm{Sr3}^\mathrm{(ZT)}) / c^2 = \num{-88.2(5)e-18}$ (see also section~\ref{sec:rate-shift-correction}).
    Therefore, we find an unperturbed frequency ratio $R = R_\mathrm{laser 2} = \num{1.495991618544900570(15)}$.
    The fractional uncertainty of this estimate is dominated by the increased systematic uncertainty of Sr3 during the measurements in late 2025 ($u_{b,{\rm Sr}} = \num{8.9E-18}$, see section~\ref{sec:inconsistencies}), followed by the statistical uncertainty ($u_a = \num{3.7E-18}$) and the ion clock's systematic uncertainty ($u_{b,{\rm Yb^+}} = \num{2.7E-18}$ \cite{san19}).
    This result is in agreement with all previously reported measurements \cite{doe21, lin25a, piz26, vis26} except for those involving Sr3 \cite{hau25, lin25a} or SYRTE-Sr2 (now: LNEOP-Sr2) \cite{lin25a}.
    The latter is likely due to an uncontrolled frequency shift in the SYRTE-Sr2 lattice clock, as already noted in the original publication \cite{lin25a}.
    Disagreement between our measurements using Sr3 in this work and in earlier publications \cite{hau25, lin25a} is expected as well (see appendix~\ref{App:Past-measurements} for a discussion).
    Our findings help explain inconsistencies found in previous optical frequency ratio measurements \cite{hau25,lin25a}.

    \section{Absolute frequency}
    \label{sec:absolute-frequency}
    In addition to the optical clock comparisons, we determine the absolute frequency of Sr3 by comparison to the PFSs CSF1 and CSF2 \cite{wey18} at PTB using a hydrogen maser as a flywheel \cite{gre16} and accounting for the correlations between measurements during averaging \cite{nos25}.
    In addition to measurements performed with the commercial clock laser, we include data from the two measurement campaigns (see figure~\ref{fig:ratio}), where we correct the Sr3 frequency for the systematic frequency bias determined in section~\ref{sec:inconsistencies}.
    The relativistic rate shifts between the clocks are $(C_\mathrm{Sr3}^\mathrm{(ZT)} - C_\mathrm{CSF1}^\mathrm{(ZT)}) / c^2 = \num{18.7(7)e-18}$ and $(C_\mathrm{Sr3}^\mathrm{(ZT)} - C_\mathrm{CSF2}^\mathrm{(ZT)}) / c^2 = \num{30.2(7)e-18}$, respectively.
    The conversion between the optical and microwave domains occurs at a frequency comb located in a different building than the maser and PFSs during one interval; and at a different comb, which is located in the same building as the maser and PFSs, otherwise.
    Therefore, we include an additional uncertainty contribution from RF cables and synthesis, $u_\mathrm{RF} = \num{3E-17}$, in the former case.
    An updated model of the maser's frequency noise is given in appendix~\ref{App:Maser}.
    Table~\ref{tab:data} summarises the results of the individual measurements and reports the average frequencies with respect to each PFS.
    The weighted average frequency of Sr3 with respect to both PFSs is $\nu(\mathrm{\textisotope[87]{Sr}}) = \qty{429228004229873.069(73)}{\hertz}$, which is consistent with other results \cite{mar24a, nos25}.
    The weights of the individual measurements and correlations of the average results to relevant quantities are reported in tables~\ref{tab:weights} and \ref{tab:correlations} in appendix~\ref{App:Correlations}.
    
    \begin{table*}[b]
        \caption{
            \label{tab:data}
            Absolute frequency measurements of the 
            \transition{$(5s5p)\,\state{3}{P}{0}$}{$(5s^2)\,\state{1}{S}{0}$}
            transition in \Sr via Sr3 and the Cs fountain clocks CSF1 and CSF2 in 2025.
            Measurements are labelled by the Modified Julian Dates (MJDs) of their centres of gravity.
            The measured frequencies are $\nu({}^{87}\mathrm{Sr}) = \qty{429 228 004 229 000}{\hertz} + \Delta\nu$ with standard measurement uncertainties $u$.
            For an individual clock $i$, $T_i$ is the total (valid) measurement duration, $u_{a,i}$ its statistical uncertainty and $u_{b,i}$ its systematic uncertainty. $u_\mathrm{ext}$ is the extrapolation uncertainty and $u_\mathrm{RF}$ an additional contribution for RF cables and the RF synthesis at the comb.
            The statistical uncertainty contributions from Sr3 are below \num{2e-18} and thus neglected.
            Averages are calculated using the weights given in table~\ref{tab:weights}.
        }
        \label{tab:freq}

        \begin{adjustbox}{width=\textwidth}
            \begin{tabular}{l|rrrl|rll|ll|rll|ll}
                \hline 
                \multicolumn{1}{c|}{} &\multicolumn{4}{c|}{Sr3}			& \multicolumn{5}{c|}{CSF1}	& \multicolumn{5}{c}{CSF2} \\
                \hline
                MJD		& $T_{\rm Sr}$& $u_{b,{\rm Sr}}$& $u_{\rm ext}$& $u_\mathrm{RF}$& $T_{\rm Cs}$& $u_{a,{\rm Cs}}$& $u_{b,{\rm Cs}}$ &  $\Delta\nu$ & $u$  &$T_{\rm Cs}$& $u_{a,{\rm Cs}}$& $u_{b,{\rm Cs}}$ & $\Delta\nu$  &  $u$ \\
                (days) 		&	(days)					& ($10^{-18}$) & \multicolumn{2}{c|}{($10^{-16}$)}  & (days)				 & 	\multicolumn{2}{c|}{($10^{-16}$)} & (Hz)& (Hz)&(days)				 & 	\multicolumn{2}{c|}{($10^{-16}$)}        & (Hz)& (Hz)\\	
                \hline
	            60748	&	1.39	&	12.0	&	1.3	&	    &	3.61	&	6.8	&	2.9	&	873.14	&	0.32	&	3.62	&	3.1	&	1.7	&	872.92	&	0.16	\\
            	60754	&	2.45	&	12.0	&	0.8	&	    &	5.90	&	5.9	&	2.4	&	873.16	&	0.28	&	5.90	&	2.4	&	1.7	&	873.01	&	0.13	\\
            	60765	&	9.29	&	13.0	&	0.4	&		&	13.90	&	3.7	&	2.2	&	873.18	&	0.19	&	13.90	&	1.6	&	1.7	&	873.14	&	0.10	\\
            	60775	&	1.58	&	13.0	&	1.3	&		&	    	&		&		&      		&     		&	3.76	&	3.0	&	1.7	&	873.27	&	0.16	\\
            	60849	&	8.99	&	12.0	&	0.4	&		&	      	&		&		&    		&	    	&	11.98	&	2.0	&	1.7	&	872.83	&	0.11	\\
            	60938	&	0.16	&	14.0	&	3.6	&		&      		&		&		&     		&     		&	2.25	&	3.9	&	1.7	&	872.73	&	0.24	\\
            	60943	&	0.68	&	7.1	    &	2.0	&		&     		&		&		&	      	&      		&	2.69	&	3.9	&	1.7	&	872.95	&	0.20	\\
            	60959	&	1.22	&	16.0	&	1.4	&	0.3	&    		&		&		&   		&	    	&	3.58	&	3.2	&	1.7	&	872.96	&	0.17	\\
	            60963	&	1.25	&	7.6	    &	1.5	&		&    		&		&		&   		&     		&	5.62	&	2.7	&	1.7	&	873.15	&	0.15	\\
            	60971	&	1.43	&	7.8	    &	1.3	&		&    		&		&		&   		&	    	&	5.40	&	2.7	&	1.7	&	873.20	&	0.15	\\
            	60977	&	1.81	&	29.0	&	1.1	&		&   		&		&		&   		&     		&	5.18	&	2.7	&	1.7	&	873.09	&	0.15	\\
                \hline										
                \textbf{Average}	&	&	&		&		&		&		&		&	\textbf{873.166}	&	\textbf{0.160}	&		&		&		&	\textbf{873.044}	&	\textbf{0.081}	\\
                \hline 
            \end{tabular}
        \end{adjustbox}
    \end{table*}

    \section{Summary and Outlook}
    \label{sec:summary}
    We have reported a full evaluation of the optical lattice clock Sr3 and the resolution of concerns regarding its validity, which had arisen from previous measurements \cite{hau25, lin25a, icon24}.
    For operation near room temperature, the clock reaches a fractional systematic uncertainty of \num{2.5e-18}.
    Multi-mode operation of the optical lattice laser has been identified as the source of frequency variations \cite{hau25}, and addressed by the installation of the lattice enhancement resonator and improved monitoring.
    Furthermore, the original interrogation laser source has been found to cause a spectral asymmetry of the atom--light interaction and a frequency bias of \num{-41(12)e-18}, which has been identified and resolved by installing a different laser source.
    Previous observations likely resulted from the combination of (quasi-)static frequency bias caused by the interrogation laser and intermittent uncompensated optical lattice light shifts caused by multi-mode operation of the lattice laser (see appendix~\ref{App:Past-measurements}).
    We have reported recent measurements of the optical frequency ratio between the clock transition in \Sr and the E3 clock transition in \YbPlus with an average value of $R = 1.495\,991\,618\,544\,900\,570(15)$, which is in agreement with all previously reported optical measurements \cite{doe21, lin25a, piz26, vis26} except the ones that were already reported subject to uncontrolled frequency shifts.
    Together with other results \cite{aep26}, our determination of $R$ improves the overall consistency of optical frequency ratio measurements, yet further comparisons of \Sr lattice clocks \cite{icon24} are warranted for cross-validation.
    Future work on Sr3 will focus on investigating the issue of laser--related spectral asymmetry further to identify the process and corroborate that the frequency bias is no longer present, carrying out comparisons to other clocks at PTB and across Europe to validate the improved consistency of optical frequency ratios or use it as a reference for applications such as chronometric levelling \cite{meh18}, contributing to TAI by regularly operating the clock at room temperature as well as upgrading the clock for cryogenic operation and evaluating the systematic effects under cryogenic conditions to reach a systematic uncertainty in the \num{e-19} decade.

    \ack{
        We thank 
        Uwe Sterr, Thomas Legero, Chun Yu Ma and Mona Kempkes for providing the ultrastable \qty{1.5}{\micro\meter} laser oscillator,
        Burghard Lipphardt for supporting the frequency ratio and absolute frequency measurements,
        André Uhde, Andreas Koczwara, Mattias Misera, Mandy Rindermann, Marion Wengel and Patrik Knigge for technical support, and
        Heiner Denker and Ludger Timmen (Leibniz Universit\"at Hannover) for their help in levelling the apparatus.
        We acknowledge financial support by
        the projects 23FUN02 CoCoRICO, 23FUN03 HIOC, 25IEM06 OCITS, and 25IEM09 ARCsecond, which have received funding from the European Partnership on Metrology, co-financed from the European Union’s Horizon Europe Research and Innovation Programme and by the Participating States;
        the project QVLS-Q1, which has received funding from the Quantum Valley Lower Saxony (QVLS), which is funded by the Volkswagenstiftung and the Ministry of Science and Culture of Lower Saxony;
        and
        the Deutsche Forschungsgemeinschaft (DFG, German Research Foundation)
        under Germany’s Excellence Strategy -- EXC-2123 and EXC-2123/2 QuantumFrontiers -- Project-ID 390837967 --
        and
        SFB~1227 DQ-\textit{mat} -- Project-ID 274200144 -- within project B02.
        This work was partially supported by the Max Planck--RIKEN--PTB Center for Time, Constants and Fundamental Symmetries.
    }
    
    \appendix

    \section{Conclusions regarding previous measurements}\label{App:Past-measurements}
    The Sr3 optical lattice clock has likely been subject to a frequency bias due to the clock interrogation laser in all measurements prior to exchanging the laser source in September 2025 (see section~\ref{sec:inconsistencies}).
    Unlike the measurements reported here, the clock comparisons reported in refs.~\cite{hau25, lin25a, piz26, icon24} cannot be corrected for this bias retrospectively because the laser source was realigned and modified over time, e.g., the laser diode was exchanged in early 2024 (i.e., after the clock comparisons reported in refs.~\cite{lin25a, piz26, icon24} and between those reported in Ref.~\cite{hau25}).

    The clock may further have been subject to uncontrolled lattice light shifts prior to the installation of the lattice enhancement resonator (see section~\ref{sec:setup:exp-sequence:optical-lattice-trapping}), i.e., during the measurement reported in refs.~\cite{hau25, lin25a, piz26, icon24}.
    The measurements in refs.~\cite{hau25, lin25a} were likely subject to uncontrolled lattice light shifts, because the frequency ratios of the Sr3 and PTB-Yb1E3 clocks reported therein differ both from the value observed when the uncontrolled lattice light shifts but not the frequency bias caused by the interrogation laser had been removed ($R_\mathrm{laser 1}$) and from the value observed after both issues had been resolved ($R_\mathrm{laser 2}$) by several \num{e-17}.
    Reference \cite{piz26} does not report a value for the frequency ratio of these two clocks because we had determined the source of the uncontrolled frequency bias and that a retrospective correction is not possible by the time of its writing.
    Nevertheless, the value of the uncorrected frequency ratio can be readily derived from the open data \cite{piz26_open_data} as $R = \num{1.495\,991\,618\,544\,900\,636\,2(64)}$.
    As this agrees with $R_\mathrm{laser 1}$ (i.e., the value observed with the same interrogation laser source after installation of the lattice enhancement resonator), the presence of an uncontrolled light shift during the measurement reported in Ref.~\cite{piz26} is less likely.
    This also applies to Ref.~\cite{icon24} as the measurements use the same data for Sr3.
    
    In conclusion, the above-mentioned previous measurements involving Sr3 \cite{hau25, lin25a, icon24, piz26} should be considered documentation of the underlying issues.
    As already discussed in the respective publications, they should not be used for any metrological analysis that would treat these results as a measurement of an undisturbed transition frequency or frequency ratio (see Ref.~\cite{cipm25} for instance).
    The results may, however, be valid for specific applications that only rely on the mid-term stability of the clock's frequency, e.g., chronometric levelling by back-to-back measurements as in Ref.~\cite{icon24}.

    \section{Maser noise model}\label{App:Maser}
    \begin{figure}[t]
        \centering
        \includegraphics[width=80mm]{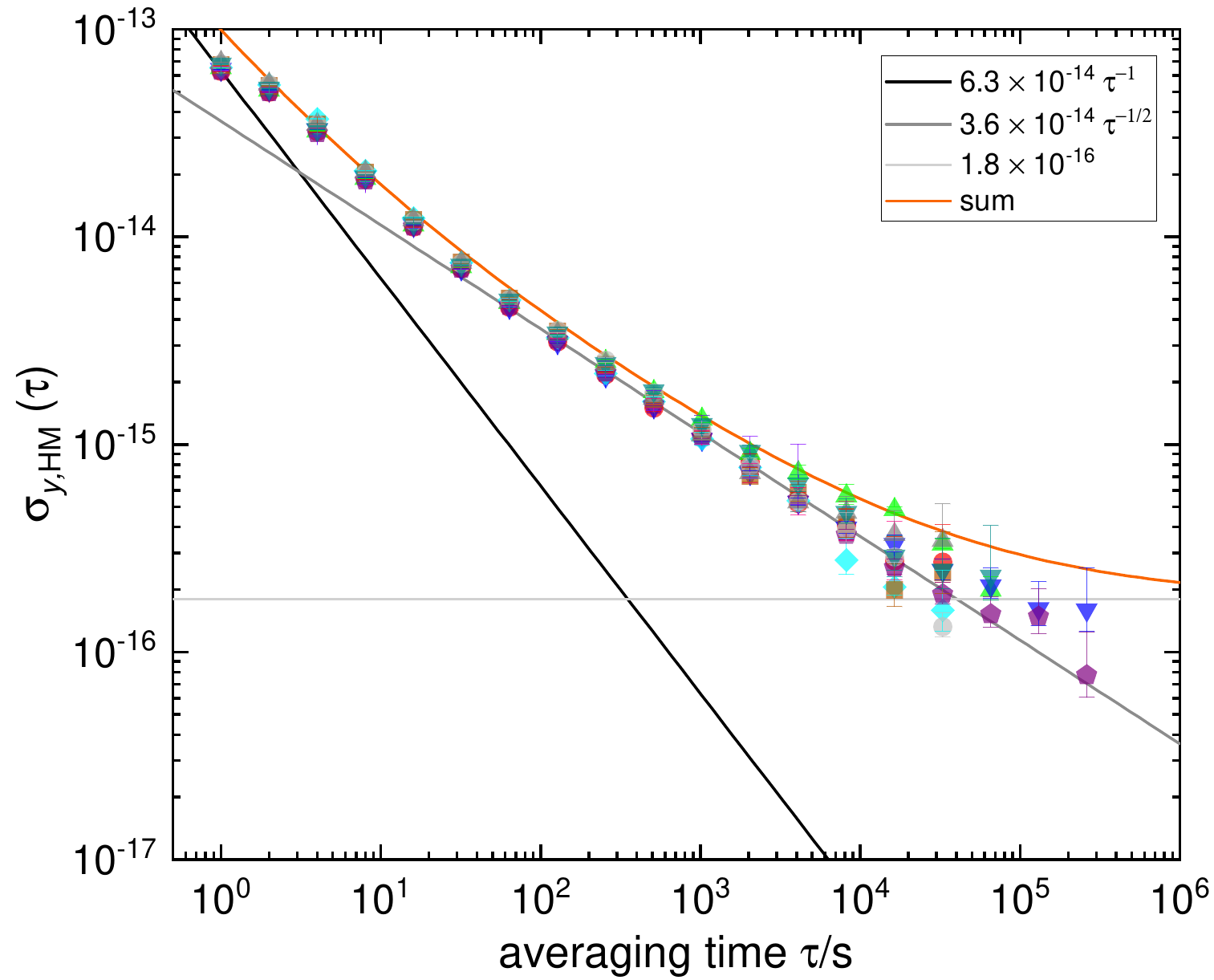}
        \caption{
            Allan deviation of the hydrogen maser measured with Sr3 for the intervals listed in  table\ref{tab:freq}.
        }
        \label{fig:MNM}
    \end{figure}
    We calculate the Allan deviation $\sigma_{y,\mathrm{HM}}$ for all intervals shown in table~\ref{tab:freq} and model the noise spectrum of the hydrogen maser as the sum of flicker frequency (FFM), white frequency (WFM) and flicker phase (FPM) noise.
    The measurements indicate that the performance of the maser changes over time, therefore we use a conservative upper limit as FFM for the modelling.
    We find the coefficients
    \begin{eqnarray}
        h_1 = \num{3.5e-26}\;\textrm{Hz}^{-2} &\Rightarrow& \; \sigma_{y,\rm{FPM}} = \num{6.3e-14}\; (\tau / \mathrm{s})^{-1} \nonumber \\
        h_0 = \num{2.6e-27}\;\textrm{Hz}^{-1} &\Rightarrow& \; \sigma_{y,\rm{WFM}} = \num{3.6e-14}\; (\tau / \mathrm{s})^{-1/2} \nonumber \\
        h_{-1} = \num{2.3e-32} &\Rightarrow& \; \sigma_{y,\rm{FFM}} = \num{1.8e-16} \label{eq:HM}		
    \end{eqnarray}
    using a cut-off frequency of \qty{0.5}{\hertz}.\\

    \section{Correlations}
    \label{App:Correlations}
    We use the same approach as described in \cite{nos25} to model the covariances between measurements and determine their weights in the averages.
    The weights used for the evaluation of the average values are given in table~\ref{tab:weights}.
    The correlations of the average values with respect to relevant quantities are reported in table~\ref{tab:correlations}.

    \begin{table*}[h]
        \centering
        \caption{
            Weights of the individual measurements in the average absolute \Sr transition frequency values measured with respect to CSF1, CSF2 or both PFSs.
        }
        \label{tab:weights}
        \begin{tabular}{l|c|c|cc}
            \hline 
            \multicolumn{1}{c|}{MJD} & \multicolumn{4}{c}{Weight}\\
            
            \multicolumn{1}{c|}{(days)} & \multicolumn{1}{c|}{CSF1 only} & \multicolumn{1}{c|}{CSF2 only} & \multicolumn{2}{c}{CSF1 \& CSF2}\\
            
            & & & \multicolumn{1}{c}{(CSF1)} & \multicolumn{1}{c}{(CSF2)}\\
            
            \hline
     		60748 & 0.149 & 0.059 & 0.030 & 0.043\\
		      60754 & 0.231 & 0.108 & 0.046 & 0.084\\
		      60765 & 0.620 & 0.257 & 0.126 & 0.202\\
		      60775 &       & 0.065 &       & 0.053\\
		      60849 &       & 0.167 &       & 0.136\\
		      60938 &       & 0.024 &       & 0.019\\
		      60943 &       & 0.037 &       & 0.030\\
		      60959 &       & 0.056 &       & 0.045\\
		      60963 &       & 0.071 &       & 0.058\\
		      60971 &       & 0.078 &       & 0.064\\
		      60977 &       & 0.078 &       & 0.063\\
            \hline 
        \end{tabular}
    \end{table*}

    \begin{table}
            \centering
            \caption{
                Correlation coefficients $r(q_i, q_j)$ of the measured average \Sr transition frequencies using either or both PFSs, $q_i$, with respect to the systematic uncertainty contributions ($\Delta_\mathrm{b}$) and each other, $q_j$.
            }
        \label{tab:correlations}
        \begin{tabular}{l|l|r}
            \hline
            $q_i$ & $q_j$ & \multicolumn{1}{l}{$r(q_i, q_j)$} \\
            \hline
            $\bar{\nu} (\mathrm{Sr}|\mathrm{CSF1})$ & $\Delta_{\mathrm{b}, \mathrm{Sr}}  $    &  $0.034$ \\
            $\bar{\nu} (\mathrm{Sr}|\mathrm{CSF1})$ & $\Delta_{\mathrm{b}, \mathrm{CSF1}}$    & $-0.631$ \\
            $\bar{\nu} (\mathrm{Sr}|\mathrm{CSF2})$ & $\Delta_{\mathrm{b}, \mathrm{Sr}}  $    &  $0.069$ \\
            $\bar{\nu} (\mathrm{Sr}|\mathrm{CSF2})$ & $\Delta_{\mathrm{b}, \mathrm{CSF2}}$    & $-0.897$ \\
            $\bar{\nu} (\mathrm{Sr})$               & $\Delta_{\mathrm{b}, \mathrm{Sr}}  $    &  $0.077$ \\
            $\bar{\nu} (\mathrm{Sr})$               & $\Delta_{\mathrm{b}, \mathrm{CSF1}}$    & $-0.280$ \\
            $\bar{\nu} (\mathrm{Sr})$               & $\Delta_{\mathrm{b}, \mathrm{CSF2}}$    & $-0.799$ \\
            $\bar{\nu} (\mathrm{Sr})$               & $\bar{\nu} (\mathrm{Sr}|\mathrm{CSF1})$ &  $0.454$ \\
            $\bar{\nu} (\mathrm{Sr})$               & $\bar{\nu} (\mathrm{Sr}|\mathrm{CSF2})$ &  $0.896$ \\
            \hline
        \end{tabular}
        \end{table}

    \clearpage
    \providecommand{\newblock}{}

\end{document}